%% file: main.tex
\newif\ifconfver
\confverfalse      %declaring conference version false
\confvertrue        %declaring conference version true

\newif\ifplainver  %declare a plain version
\plainvertrue
\newif\ifhide  %hide something, like a  proof
\hidetrue
\ifplainver
    \confverfalse   %automatically disable conf. version argument if it's plain
\fi

\ifconfver
     \documentclass[10pt,twocolumn,twoside]{IEEEtran}
\else
    \ifplainver
        \documentclass[11pt]{article}
        \usepackage{fullpage}
    \else
        \documentclass[12pt,draftcls,onecolumn]{IEEEtran}
    \fi
\fi

\usepackage{etoolbox}%
\usepackage{xpatch}
\usepackage{blindtext}
\usepackage{setspace}

\usepackage{tocloft}%
\newlength{\articlesectionshift}%
\let\LaTeXStandardSection\section
\let\LaTeXStandardTheSection\thesection
\let\LaTeXStandardTheSubSection\thesubsection
\let\LaTeXStandardTheSubSubSection\thesubsubsection
\let\LaTeXStandardTheParagraph\theparagraph

\makeatletter
\newcounter{titlecounter}

\xpretocmd{\maketitle}{\ifnumgreater{\value{titlecounter}}{1}}{\clearpage}{}{} % Well, this is lazy at the end ;-)
\xpatchcmd{\maketitle}{\let\maketitle\relax\let\@maketitle\relax}{\refstepcounter{titlecounter}%
  \addtocontents{toc}{\begingroup\addtolength{\cftsecindent}{-\articlesectionshift}}%
  \addcontentsline{toc}{section}{\protect{\numberline{\thetitlecounter}{\@title~ \@author}}}%
  \addtocontents{toc}{\endgroup}
}{%
  \typeout{Patching was successful}
}{%
  \typeout{patching failed}
}%

\def\@IEEEdestroythesectionargument#1{\LaTeXStandardSection{#1}}%

\xapptocmd{\maketitle}{%
\renewcommand{\thesection}{\LaTeXStandardTheSection}%
\renewcommand{\thesubsection}{\LaTeXStandardTheSubSection}%
\renewcommand{\thesubsubsection}{\LaTeXStandardTheSubSubSection}%
\renewcommand{\theparagraph}{\LaTeXStandardTheParagraph}%
}{}{}%

\@addtoreset{section}{titlecounter}

\usepackage{calc,amsfonts,amssymb,amsmath,bm,url,xcolor,theorem,graphicx,cite}
\usepackage{algorithm}
\usepackage{algorithmic}
\IfFileExists{soul.sty}{\usepackage{soul}}{}
\usepackage{enumerate}
\IfFileExists{bbm.sty}{\usepackage{bbm}}{\let\mathbbm\mathbf}
\usepackage{shortcuts_OPT}
\usepackage{multirow}
\usepackage{subcaption}
\usepackage{array}
\usepackage{booktabs}

\usepackage{pifont}%

\usepackage{dblfloatfix}

\ifconfver \else \usepackage{titling} \fi

\usepackage{eqparbox}

\definecolor{orange}{RGB}{255,107,0}

\newtheorem{Lemma}{Lemma}
\newtheorem{Prop}{Proposition}
\newtheorem{Theorem}{Theorem}

\newtheorem{Corollary}{Corollary}

\theorembodyfont{\rmfamily}

\input{sym_marco.tex}

\newcolumntype{M}[1]{>{\centering\arraybackslash}m{#1}}

\usepackage{tikz}
\usetikzlibrary{arrows.meta}
\usetikzlibrary{decorations}
\usetikzlibrary{calc}
\usetikzlibrary{shapes.geometric}
\usetikzlibrary{external}

\begin{document}
% BEGIN LINKED OUTPUT
% Both parts are typeset in one job so that counters and citations stay in sync.
% Only the requested pages reach the PDF. A combined proof keeps both parts.
\makeatletter
\newif\ifHidePart
\AddToHook{shipout/before}[partI]{\ifHidePart\DiscardShipoutBox\fi}
\let\NormalPartWrite\protected@write
% A discarded page loses its delayed writes. Record its labels now instead.
\long\def\HiddenPartWrite#1#2#3{%
  \begingroup
    #2%
    \let\protect\@unexpandable@protect
    \edef\reserved@a{\immediate\write#1{#3}}%
    \reserved@a
  \endgroup
  \if@nobreak\ifvmode\nobreak\fi\fi}
\newcommand{\HideCurrentPart}{%
  \HideParttrue\let\protected@write\HiddenPartWrite}
\newcommand{\PrintCurrentPart}{%
  \HidePartfalse\let\protected@write\NormalPartWrite}
\ifdefined\SupplementOnly\HideCurrentPart\fi
\newcommand{\StartSupplement}{%
  \immediate\write\@auxout{\string\providecommand\string\PartISupplementBoundary{}}%
  \ifdefined\SupplementOnly
    \PrintCurrentPart
  \else
    \ifdefined\CombinedProof\else\HideCurrentPart\fi
  \fi}
\makeatother
% END LINKED OUTPUT

\bibliographystyle{IEEEtran}

%--- I do things quite strangely here to accommodate three style modes.
%--- input title and abstract here; it applies to all modes
%--- it's too complex to do authors or they are input for each mode
\newcommand{\papertitle}{
First-Order Methods for Multiuser MISO Sum-Rate Maximization: Part I---Unified Convergence Analysis for WMMSE and Gradient-Based Methods
}

\newcommand{\paperabstract}{
In the context of multiuser MIMO sum-rate maximization, the weighted minimum mean square error (WMMSE) method has been widely employed. In this paper, we study the convergence characteristics of the WMMSE method for the multiuser MISO scenario. While the WMMSE method is known to guarantee convergence to a stationary point, few studies explore the convergence rate. This paper is divided into two parts. In part one, we analyze the WMMSE method by building a flexible majorization-minimization  framework: the constraint needs only be convex; a possibly non-convex penalty function can be incorporated into the problem; inexact minimization of the majorization surrogate is permitted. By delving into the inherent nature of the MISO rate function, specifically, quadratically generalized Lipschitz continuity and gradient-based majorization surrogate properties, we show the following. First, the WMMSE method is guaranteed to find an $\epsilon$-near stationary point in $\mathcal{O}(1/\epsilon^2)$ iterations. Second, our analysis result suggests that the WMMSE method may converge slowly at high SNRs, and our numerical results demonstrate that this generally occurs. Third, our analysis framework also applies to the recently proposed XMMSE method, the proximal gradient method, and inexact  implementations of WMMSE and the above methods. From the framework we also derive a one-SVD (singular value decomposition) WMMSE variant for the sum-power constraint case. Numerical results illustrate that this new WMMSE method runs faster than the WMMSE method and several existing methods. 
}

%--------

\ifplainver

%    \date{May 30, 2014}

    \title{\papertitle}

    \author{Mingjie Shao$^\dag$, Wing-Kin Ma$^\ddag$, Ya-Feng Liu$^\S$ and Meng Xu$^\dag$ \\[1em]
    $^\dag$State Key Laboratory of Mathematical Sciences,\\ Academy of Mathematics and Systems Science, Chinese Academy of Sciences, Beijing, China\\[0.5em]
     $^\ddag$Department of Electronic Engineering, The Chinese University of Hong Kong, \\
    Hong Kong, China\\[0.5em]
    $^\S$Ministry of Education Key Laboratory of Mathematics and Information Networks, \\
    School of Mathematical Sciences, Beijing University of Posts and Telecommunications,\\
     Beijing, China\\[1em]
     Email: mingjieshao@amss.ac.cn, wkma@ee.cuhk.edu.hk,
     yafengliu@bupt.edu.cn,\\
     xumeng22@mails.ucas.ac.cn
    }

    \maketitle

    \begin{abstract}
    \paperabstract
   \end{abstract}

\else
    \title{\papertitle}

    \ifconfver \else {\linespread{1.1} \rm \fi

    \author{Mingjie Shao, Wing-Kin Ma, Ya-Feng Liu and Meng Xu}
%    \thanks{This work was supported by a General Research Fund (GRF) of the Research Grant Council (RGC), Hong Kong, under Project ID CUHK 142017318. The conference version of this paper appeared in ICASSP 2021.}
%}

    \maketitle

    \ifconfver \else
        \begin{center} \vspace*{-2\baselineskip}
        %11th Revision, \today \\[2\baselineskip]
        \end{center}
    \fi

    \begin{abstract}
    \paperabstract
    \end{abstract}

%    \begin{keywords}\vspace{-0.0cm}
%        ...
%    \end{keywords}


    \ifconfver \else \IEEEpeerreviewmaketitle} \fi

 \fi

\ifconfver \else
    \ifplainver \else
        \newpage
\fi \fi

%--------------------------------------
%--------------------------------------

% \makeatletter{\renewcommand*{\@makefnmark}{}
% 	\footnotetext{The work of Mingjie Shao was supported by the National Natural Science Foundation of China (NSFC) under Grant 62401340, 62588101 and by CAS Pioneer Hundred Talents Program. The work of Wing-Kin Ma was supported by a CUHK Direct Grant under Project ID 511671685. The work of Ya-Feng Liu and Meng Xu was supported in part by the NSFC under Grant 12371314, the National Key R\&D Program of China under Grant 2024YFA1014203, and the Fundamental Research Funds for the Central Universities.}\makeatother}

   % \makeatletter{\renewcommand*{\@makefnmark}{}
%	\footnotetext{Mingjie Shao and Meng Xu are with the State Key Laboratory of Mathematical Sciences, Academy of Mathematics and Systems Science, Chinese Academy of Sciences, Beijing 100190, China (email:  mingjieshao@amss.ac.cn; xumeng22@mails.ucas.ac.cn).}\makeatother}
%    
%    \makeatletter{\renewcommand*{\@makefnmark}{}
%	\footnotetext{Wing-Kin Ma is with the   Department of Electronic Engineering, The Chinese University of Hong Kong, 
%    Hong Kong, China (e-mail: wkma@ee.cuhk.edu.hk).}\makeatother}
%
%    \makeatletter{\renewcommand*{\@makefnmark}{}
%	\footnotetext{Ya-Feng Liu is with the Ministry of Education Key Laboratory of Mathematics and Information Networks, School of Mathematical Sciences, Beijing University of Posts and Telecommunications, Beijing 102206, China (e-mail: yafengliu@bupt.edu.cn).}\makeatother}

\section{Introduction}

This paper considers the weighted minimum mean square error (WMMSE) method~\cite{christensen2008weighted,shi2011iteratively},
a popular precoding optimization method for sum-rate maximization of multiuser MIMO channels.

\subsection{Historical Background}

It is meaningful to pause a moment to look back so that we can better reflect on the present.
In the 1990s and early 2000s there was already work on transmit beamforming optimization (see, e.g., \cite{yang1998optimal,rashid1998transmit,bengtsson2018optimum}),
wherein transmit degrees of freedom and  channel state information at the transmitter (CSIT) were utilized to serve multiple users.
The idea was new at the time, and it drew a distinction from another branch of MIMO studies that explored spatial multiplexing and diversity without CSIT (see, e.g., \cite{tse2005fundamentals} and the references therein).
It was not until the 2000s that multiuser MIMO and its optimization received widespread interest.
Point-to-point MIMO with CSIT, the precursor of multiuser MIMO, was considered  \cite{scaglione2002optimal,palomar2003joint,ding2003minimum};
in particular, the minimum mean square error (MMSE)-based designs were thoroughly examined.
There was interest in various multiuser scenarios, e.g., from single-cell downlink to multi-cell coordinated downlink to competing interference channels, leading to 
different precoding designs such as fixed-point methods \cite{schubert2004solution}, block diagonalization \cite{spencer2004zero}, iterative water-filling \cite{yu2002distributed} and interference pricing  \cite{schmidt2009distributed}.
It soon became clear that researchers needed to bring notions from optimization (including game theory and complexity theory) to meet design challenges (e.g., better power efficiency, user satisfaction and/or throughput) and to better understand problem natures (e.g., does an equilibrium exist, is the problem solvable, and where do we see performance limits)~\cite{wiesel2006linear,huang2009rank,luo2008dynamic,liu2010coordinated,scutari2008competitive}.

MMSE-based designs were one of the focuses  in the 2000s \cite{serbetli2004transceiver,luo2004transceiver,hunger2006alternating,shi2007downlink,shi2008downlink2}.
Employing the mean square errors (MSEs) of received information signals as the performance measure,
this class of designs considers minimization of an MSE objective, such as the user-wise sum-MSE and the user-wise max-MSE, with respect to (w.r.t.) the transmit (Tx) and receive (Rx) beamformers.
Such design optimization problems are generally non-convex due to the coupling of the Tx and Rx beamformers.
Interestingly, for point-to-point MIMO, the design problems have simple elegant solutions for a wide class of MSE objectives and under the typical sum-power constraint~\cite{scaglione2002optimal,palomar2003joint}.
Also, for sum-MSE minimization of multiuser MIMO uplink channels, the problem may be solved by convex optimization \cite{luo2004transceiver}.
Unfortunately these results do not hold for multiuser MIMO downlink channels, and it is now commonly accepted that the working method is alternating minimization between the Tx and Rx beamformers \cite{serbetli2004transceiver,hunger2006alternating,shi2007downlink,shi2008downlink2}.

In around the mid 2000s there was interest in throughput optimization designs that take the information-theoretic achievable rates as the measure.
It was natural to question how the MMSE design concepts could be used to tackle such problems.
While the relationship between the MMSE and achievable rate was already known 
in point-to-point MIMO studies \cite{scaglione2002optimal,palomar2003joint} (see also \cite{cioffi1997generalized}), 
the challenge was that the achievable rates of different users are coupled w.r.t. the Tx beamformers.
%In fact, maximizing the sum achievable rate is NP-hard in general \cite{luo2008dynamic}.
In fact, maximizing the sum rate is NP-hard at least for interference channels \cite{luo2008dynamic,liu2010coordinated}.
%{\red [Ya-Feng: comment. Careful writing, implies the problem is hard, but does not say sum-rate max is NP-hard for downlink beamforming]}
The work \cite{shi2008rate} was among the earliest MMSE-based designs for the sum-rate maximization problem.
It exploited an MMSE-rate identity and applied an MSE uplink-duality result to derive an alternating minimization method.
The notable part is that the Tx power optimization was formulated as a geometric program (GP).
However, the method requires solving a GP at each iteration, which can be computationally burdensome.
The WMMSE work \cite{christensen2008weighted}, which came shortly after the aforementioned work, also utilized the MMSE-rate identity.
What differs was that the authors thereof drew a connection between the sum-rate problem and the weighted sum-MSE minimization problem.
Taking insight from that connection, they introduced a log-determinant reformulation and used it in conjunction with alternating sum-MSE minimization \cite{serbetli2004transceiver,hunger2006alternating} to derive an alternating minimization method---the WMMSE method we know today.
The method is practically efficient; it has lightweight alternating updates under the sum-power constraint.
WMMSE's convergence to a stationary point was subsequently analyzed in \cite{shi2011iteratively,razaviyayn2013unified}.

The WMMSE method has been widely used since its introduction in the late 2000s. 
For example, 
it was extended to cross-layer designs such as user scheduling \cite{razaviyayn2013joint}, base station assignment \cite{hong2013joint}, base station activation \cite{liao2014base} and network provisioning \cite{baligh2014crosslayer}.
It was also used in reconfigurable intelligent surface (RIS)-assisted multiuser MIMO systems~\cite{guo2020weighted} and in integrated sensing and communication (ISAC) MIMO systems \cite{guo2023bistatic}.
The structure of WMMSE was adopted to build model-inspired deep neural networks for multiuser MIMO precoding designs \cite{hu2020iterative,pellaco2021matrix}.
A complexity reduction method, which exploits the channel subspace, was developed for WMMSE \cite{zhao2023rethinking}.
The extension 
%from the sum-power constraint 
to the per-antenna power constraint was considered \cite{zhao2023rethinking}.

The developments of the WMMSE method have transcended from an MMSE-based design to a technique from a broad optimization framework, namely, the block sum upper-bound minimization (BSUM) framework~\cite{razaviyayn2013unified}.
It is worth noting that different optimization frameworks, with application to multiuser MIMO, emerged around the same time and in the 2010s \cite{scutari2013decomposition,hong2015decomposition,scutari2016parallel,scutari2016parallel-pt2,shen2018fractional}.
For example, in \cite{shen2018fractional}, the authors established a fractional programming framework and showed an equivalent relationship with WMMSE.
More recently, the works \cite{zhang2023discerning,shen2024accelerating} considered majorization minimization (MM) and showed its links to WMMSE and the projected gradient descent method.
In addition, the work \cite{yang2026wmmse} introduced an improved WMMSE method called XMMSE.
Instead of using the by-now-standard log-determinant reformulation, XMMSE employed a reformulation based on the fundamental theorem of calculus, which led to a notably different weighted MMSE form.

We close this subsection by commenting that researchers' early efforts on MMSE designs paved the way of WMMSE as we look closely, while advances of optimization in recent years shaped WMMSE into an efficient widely-applicable technique.

\subsection{This Work}

In this paper we analyze the convergence rate of the WMMSE method---how many iterations are sufficient to find an $\epsilon$-near stationary point?
While the WMMSE method is known to converge to a stationary point, the focus has been on asymptotic convergence in all of the existing results that we are aware of.
To show the convergence rate, the innate characteristics of the achievable rates, particularly, the Lipschitz-related properties, need to be better understood.
Such properties appear to have been largely unexplored in the prior literature.
Focusing on the multiuser MISO scenario, we provide a careful analysis of the rate function.
From the insight gained, we establish an analysis framework that covers not only the WMMSE method, but also the proximal gradient descent and XMMSE methods.
In particular, the aforementioned methods can be seen as first-order methods 
%that share similar structures, 
of the same kind,
as we will explain.
Following the MM analysis proof by Mairal \cite{mairal2013optimization}, we show that an $\epsilon$-near stationary point can be found in $\mathcal{O}(1/\epsilon^2)$ iterations.
Our study also leads to the following results.
\begin{enumerate}[1.]
    \item Intriguingly, our analysis result suggests that the convergence may become slower if the SNR goes higher. Our numerical results will show that the aforementioned occurs in practice.

    \item Our analysis result also applies to the inexact variants of WMMSE (or any method that falls in our framework), wherein the Tx beamformer update is inexactly solved for the practical consideration of computational efficiency.
    This result is useful for cases such as sparse beamforming \cite{hong2013joint,mehanna2013joint} and the per-antenna power constraint \cite{zhao2023rethinking},  wherein the Tx beamformer update does not have a simple solution and requires a solver.

    \item 
    %As an outgrowth of 
    Based on
    our analysis, we derive a relaxed WMMSE (RWMMSE) method for the sum-power constraint case. It has a lower per-iteration computational cost than the WMMSE.
    In particular, WMMSE requires a singular value decomposition (SVD) computation and line search at each Tx beamformer update \cite{shi2011iteratively}.
    RWMMSE requires only an SVD pre-computation, and the same SVD  is reused for all the updates.
    
\end{enumerate}

Our study also gives rise to further results, namely, ergodic rate maximization, extrapolation for acceleration, and rate-utility maximization.
They will be covered in part two of this paper.
We should mention that, in \cite{yin2027exact}, we applied inexact WMMSE to sparse beamforming, and the results thereof can be seen as supplemental numerical demonstration of this work.

\subsection{Organization}

The remainder of this part-one paper is organized as follows.
Section~\ref{sect:notation} describes the notation and convention.
Section~\ref{sec:review} reviews the WMMSE and related methods.
Section~\ref{sec:mlops} presents our rate-function analysis results.
Section~\ref{sec:conv_ana} establishes our convergence analysis framework, describes the implications, and introduces the RWMMSE method.
Section~\ref{sec:simulation} provides numerical results.
Section~\ref{sec:conc} gives a conclusion.

%--------------------------------------------------------------------------------

\section{Notation and Definitions}
\label{sect:notation}

Our notation is standard.
Unless otherwise specified,
boldfaced lowercase and capital letters represent vectors and matrices, respectively (resp.).
The symbols $\Rbb$, $\Rbb_+$, $\Rbb_-$,
and $\Cbb$ denote the sets of real numbers, non-negative numbers, non-positive numbers,
and complex numbers, resp.
The superscripts $^\top$, $^\her$, $^{-1}$, and $^\dag$ denote the transpose, Hermitian transpose, inverse, and pseudo inverse, resp.;
$\bx \geq \by$ means that $x_i \geq y_i$ for all $i$;
${\rm tr}(\cdot)$ denotes the trace;
$\otimes$ denotes the Kronecker product;
$\Re(\cdot)$ and $\Im(\cdot)$ denote the real and imaginary components of the argument, resp.
The notation $(x_1,\ldots,x_n)$ is synonymous with $[~ x_1,\ldots,x_n ~]^\top$, and similarly $(\ba,\bb,\ldots,\bz) = [~ \ba^\top, \bb^\top, \ldots, \bz^\top ~]^\top$.
The symbol
$\bzero$ denotes an all-zero vector or matrix; 
$\be_i = ( \bzero,1, \bzero)$ denotes   a  unit vector with $1$ being at the $i$-th component;
$\bI$ denotes an identity matrix.
The notation $\bx \sim \setD$ means that $\bx$ is distributed according to a distribution $\setD$; $\Exp[\cdot]$ denotes the expectation operation; $\mathcal{CN}(\bmu,\bSig)$ denotes a multivariate complex circular Gaussian distribution with mean $\bmu$ and covariance $\bSig$.
The $p$-norm of a vector $\bx$ is denoted by 
$\| \bx \|_p$;
%$\| \bx \|_p = ( \sum_{i=1}^n |x_i|^p )^{1/p}$, where $p \geq 1$.
the $2$-norm (or spectral norm) and Frobenius norm of a matrix $\bX$ is denoted by $\| \bX \|_2$ and $\| \bX \|_\fro$, resp.;
$\sigma_{\rm max}(\bX)$ denotes the largest singular value of $\bX$.
The inner product of two vectors $\bx, \by$ is denoted by $\langle \bx, \by \rangle = \bx^\top \by$ if $\bx, \by \in \Rbb^n$, and by $\langle \bx, \by \rangle = \Re(\bx^\her \by)$ if $\bx, \by \in \Cbb^n$.

Furthermore,
the symbol $\Sbb^n$ denotes the set of symmetric matrices in $\Rbb^{n \times n}$;
$\Sbb^n_+$ denotes the set of positive semidefinite (PSD) matrices in $\Sbb^n$; $\Hbb^n$ denotes the set of Hermitian matrices in $\Cbb^{n \times n}$;
$\Hbb^n_+$ denotes the set of PSD matrices in $\Hbb^n$.
Let $\bA, \bB \in \Hbb^n$ (or $\Sbb^n$).
The notation $\bA \succeq \bB$ means that $\bA - \bB$ is PSD;
$\lambda_{\rm max}(\bA)$ denotes the largest eigenvalue of $\bA$;
the notation $\bA^{1/2}$ denotes the PSD square root of a PSD $\bA$, i.e., $\bA^{1/2} \bA^{1/2} = \bA$ and $\bA^{1/2} \in \Hbb_+^n$ (or $\Sbb_+^n$).

Let $f$ be some function.
The domain of $f$ is denoted by ${\rm dom}(f)$.
%Consider 
Let
$f: \Rbb^n \rightarrow \Rbb$.
The gradient of $f$ at $\bx$ is denoted by $\nabla f(\bx) = ( \partial f(\bx)/\partial x_1,\ldots,\partial f(\bx)/\partial x_n)$, where $\partial f(\bx)/\partial x_i$ denotes the partial derivative of $f$ 
%with respect to (w.r.t.)  
w.r.t.
$x_i$.
The Hessian of $f$ at $\bx$ is denoted by $\nabla^2 f(\bx) \in \Sbb^n$, whose $(i,j)$-th component equals $\partial^2 f(\bx)/\partial x_i \partial x_j$.
%Consider 
Let
$f: \Cbb^n \rightarrow \Rbb$.
The gradient of $f$ at $\bx$ in this case 
is defined as $\nabla f(\bx) = \nabla_{\Re(\bx)} f(\bx) + \jj \nabla_{\Im(\bx)} f(\bx),$
where $\nabla_{\Re(\bx)} f$ and $\nabla_{\Im(\bx)} f$ are the gradients %with respect to (w.r.t.) 
w.r.t.
$\Re(\bx)$ and $\Im(\bx)$, resp.; $\jj = \sqrt{-1}$ is the unit imaginary number.

Let $f: \Rbb^n \rightarrow \Rbb$.
The directional derivative of $f$ at $\bx \in \Rbb^n$ in direction $\bd \in \Rbb^n \setminus \{ \bzero \}$ is defined as 
\[
f'(\bx;\bd) = \lim_{t \rightarrow 0^+} \frac{ f(\bx + t \bd ) - f(\bx) }{t},
\]
assuming that the limit exists.
We call $f$ directionally differentiable at $\bx$ if $f'(\bx;\bd)$ exists for all $\bd$, and 
we say that $f$ is directionally differentiable if $f$ is directionally differentiable at any $\bx \in \Rbb^n$.
If $f$ is differentiable, then $f'(\bx;\bd) = \langle \nabla f(\bx),\bd \rangle$.
The above notion readily extends to the complex-domain case $f: \Cbb^n \rightarrow \Rbb$.

Let $f: \Rbb^n \rightarrow \Rbb$.
A function $g(\cdot|\cdot): \Rbb^n \times \Rbb^n \rightarrow \Rbb$ is called a majorant of $f$ if $f(\by) \leq g(\by|\bx)$ for all $\bx, \by \in \Rbb^n$ and $f(\bx) = g(\bx|\bx)$ for all $\bx \in \Rbb^n$.

%--------------------------------------------------------------------------------

\section{Review of WMMSE and Related Methods}
\label{sec:review}

In this section we describe the sum-rate problem and review the WMMSE and related methods.

%----------
\subsection{The Sum-Rate Problem}

We consider a sum-rate maximization problem arising from a standard multiuser MISO downlink communication scenario.
The signal model leading to the problem is reviewed in Appendix~\ref{supp_sec:model}.
%Section~\ref{supp_sec:model} of the supplemental material.
The sum-rate problem is as follows:
\begin{equation}
    \label{eq:sum_rate_prob}
    \min_{\bw} \, \underbrace{- \left[ \sum_{i=1}^K \log(1+{\sf SINR}_i(\bw)) \right]}_{=\phi(\bw)} + \rho(\bw) 
    \quad \text{s.t.} ~ \bw \in \setW,
\end{equation}
where  $\bw = (\bw_1,\ldots,\bw_K) \in \Cbb^{NK}$;
$\setW \subseteq \Cbb^{NK}$ is a constraint set which is non-empty and convex;
$\rho: \Cbb^{NK} \rightarrow \Rbb$ is a penalty function which is directionally differentiable;
$\log(1+{\sf SINR}_i(\bw))$ is 
the achievable rate of the $i$-th user;
\[
    {\sf SINR}_i(\bw) = \frac{| \bh_i^\her \bw_i |^2}{\sum_{j \neq i} | \bh_i^\her \bw_j |^2 + %\sigma_i^2
    \sigma_v^2
    }
\]
is the received signal-to-interference-and-noise ratio (SINR) of the $i$-th user;
$\bh_i \in \Cbb^N$ is the channel from the base station to the $i$-th user;
$\bw_i \in \Cbb^N$ is the transmit beamforming vector for the $i$-th user;
%$\sigma_i^2$ is the noise power at the the $i$-th user's side;
$\sigma_v^2 > 0$ is the noise power;
$N$ is the number of transmit antennas at the base station;
$K$ is the number of users.
We will use the classic sum-power constraint case 
\begin{equation}
    \label{eq:sumpow_con}
    \rho(\bw) = 0, \qquad \setW = \{ \bw \in \Cbb^{NK} \mid \| \bw \|_2^2 \leq P \},
\end{equation}
where $P$ is the sum-power limit,
to illustrate ideas and provide numerical demonstrations, although the analysis results to be presented are not restricted by that.
Our problem setting applies to any directionally differentiable $\rho$ and convex $\setW$, which covers the per-antenna power constraint 
%\[
$\setW = \{ \bw \in \Cbb^{NK} \mid \| \bar{\bw}_i \|_2^2 \leq P_i ~\forall i \},$
%\]
where  $\bar{\bw}_i = (w_{i,1},\ldots,w_{i,K})$  and $P_i$ is the power limit of the $i$-th transmit antenna;
the sparse penalty $\rho(\bw) \propto \sum_{i=1}^K \| \bw_i \|_2$ for user selection~\cite{hong2013joint};
the sparse penalty $\rho(\bw) \propto \sum_{i=1}^N \| \bar{\bw}_i \|_2$ for antenna selection~\cite{mehanna2013joint}.

%----------
\subsection{The WMMSE Method}

We review 
the WMMSE method for the sum-rate problem \eqref{eq:sum_rate_prob}.
The method was originally derived as an alternating minimization method,
 and here we describe it by the majorization-minimization (MM) view \cite{Razaviyayn2013stoc}.
There are two key components.
The first is the minimum mean square error (MMSE)-SINR identity
\begin{equation}
    \label{eq:mmse_sinr_id}
    \frac{1}{1+{\sf SINR}_i(\bw)} = {\sf MMSE}_i(\bw):= \min_{u_i \in \Cbb} \, {\sf MSE}_i(\bw,u_i),
\end{equation}
where ${\sf MSE}_i$ is a mean square error (MSE) function
\ifconfver
\begin{align*}
& {\sf MSE}_i(\bw,u_i) =  \\
& \qquad 1 - 2 \langle u_i, \bh_i^\her \bw_i \rangle + |u_i|^2 \left( \sum_{j=1}^K | \bh_i^\her \bw_j |^2 + \sigma_v^2 \right);
\end{align*}
\else
\begin{align*}
{\sf MSE}_i(\bw,u_i) =    1 - 2 \langle u_i, \bh_i^\her \bw_i \rangle + |u_i|^2 \left( \sum_{j=1}^K | \bh_i^\her \bw_j |^2 + \sigma_v^2 \right);
\end{align*}
\fi
see the literature \cite{tse2005fundamentals} or the short review in  Appendix~\ref{supp_sec:mmse_sinr_id}.
 %Section~\ref{supp_sec:mmse_sinr_id}
%of the supplemental material.
The second is concave majorization, specifically,
\begin{equation}
    \label{eq:log_jensen2}
    \log(y) \leq \log(x) + \frac{1}{x}(y-x), \qquad x,y > 0,
\end{equation}
where we apply the first-order condition for concave functions to $\log$.
Let $\bar{\bw} \in \Cbb^{NK}$ be given. Let
\[
    \bar{u}_i = \argmin_{u_i \in \Cbb} {\sf MSE}_i(\bar{\bw},u_i),
    \qquad 
    \overline{\sf MMSE}_i= {\sf MMSE}_i(\bar{\bw}).
\]
We have a majorization bound
\begin{equation}
    \label{eq:wmmse_mm_step}
    \begin{aligned}
    \phi(\bw) & = \sum_{i=1}^K \log( {\sf MMSE}_i(\bw) ) \\
    & \leq \sum_{i=1}^K \log( {\sf MSE}_i(\bw,\bar{u}_i) )
     \\
    & \leq \sum_{i=1}^K \Bigg[ \log(\overline{\sf MMSE}_i) + \frac{{\sf MSE}_i(\bw,\bar{u}_i)}{\overline{\sf MMSE}_i}  - 1  \Bigg] \\
    & := \psi_{\rm wmmse}(\bw|\bar{\bw}).
\end{aligned}
\end{equation}
In particular, it can be verified that $\psi_{\rm wmmse}(\bar{\bw}|\bar{\bw}) = \phi(\bar{\bw})$.
Hence, $\psi_{\rm wmmse}$ is a majorant of 
%the minus sum-rate function 
$\phi$.
Consider the MM 
\begin{equation}
    \label{eq:wmmse_method}
    \bw^{k+1} \in \argmin_{\bw \in \setW} \, \psi_{\rm wmmse}(\bw|\bw^k) + \rho(\bw),
 %   \quad k=0,1,\ldots
\end{equation}
for $k=0,1,\ldots$
 The above is called the WMMSE method.
%This MM is identical to the WMMSE method~\cite{shi2011iteratively}, which uses an alternating minimization view to describe \eqref{eq:wmmse_mm_step}.
For the sum-power constraint case~\eqref{eq:sumpow_con},
each MM step in \eqref{eq:wmmse_method} can be solved by a line search algorithm which requires one singular value decomposition (SVD) computation; see \cite{shi2011iteratively} or the review in Appendix~\ref{supp_sec:line_search}.
% Section~\ref{supp_sec:line_search} of the supplemental material. 
We illustrate the pseudo-code form of WMMSE in Algorithm~\ref{Alg:wmmse}.

\begin{algorithm}[H]
	\caption{WMMSE method for the sum-rate problem \eqref{eq:sum_rate_prob}}

	\begin{algorithmic}[1]
		 \STATE {\bf given} a starting point $\bw$ %In our notations,

		\REPEAT

		\STATE  $ u_i  \leftarrow \frac{1}{\sum_{j=1}^{K}  |\bh_i^{\her}\bw_j|^2 + \sigma_v^2 } \bh_i^{\her} \bw_i, \quad i=1,\ldots, K$

%\STATE $\bu =   \frac{1}{1+ \bx^\her \bC \bx} \bF^\her \bx$

\smallskip

\STATE $\theta_i   \leftarrow \frac{1}{1- u_i^{*}\bh_i^{\her} \bw_i}, \quad i=1,\ldots, K$ 
\smallskip

\STATE $\bw \leftarrow \argmin_{\bw \in \setW} \sum_{i=1}^K \theta_i {\sf MSE}_i(\bw,{u}_i) + \rho(\bw)$
\smallskip

%\STATE $ i \leftarrow i+1$;
		\UNTIL {a stopping rule is met}

        \STATE {\bf output} $\bw$

	\end{algorithmic}\label{Alg:wmmse}

\end{algorithm}

%----------
\subsection{WSR-MM+ or  Proximal Gradient }
\label{sect:wsr_mm+}

We review two more methods. The first one is WSR-MM+ \cite{zhang2023discerning,shen2024accelerating}.
Observe that the WMMSE majorant in \eqref{eq:wmmse_mm_step} equals 
\ifconfver
\begin{equation}
    \label{eq:wmmse_maj_t}
    \begin{aligned}
        & \psi_{\rm wmmse}(\bw|\bar{\bw})  =  
        {\rm const.}
        %- 2 \sum_{i=1}^K \langle \underbrace{\bar{\theta}_i \bar{u}_i \bh_i}_{= \bar{\bb}_i}, \bw_i \rangle 
        \\
        & 
        %\bar{a} 
        - 2 \sum_{i=1}^K \langle \underbrace{\bar{\theta}_i \bar{u}_i \bh_i}_{= \bar{\bb}_i}, \bw_i \rangle + \sum_{i=1}^K \bw_i^\her \underbrace{\Bigg(  \sum_{j=1}^K \bar{\theta}_j |\bar{u}_j|^2 \bh_j \bh_j^\her \Bigg)}_{=\bar{\bm M}} \bw_i,
    \end{aligned}
    %\nonumber 
\end{equation}
\else
\begin{equation}
    \label{eq:wmmse_maj_t}
    \begin{aligned}
        \psi_{\rm wmmse}(\bw|\bar{\bw})  =  
        {\rm const.} - 2 \sum_{i=1}^K \langle \underbrace{\bar{\theta}_i \bar{u}_i \bh_i}_{= \bar{\bb}_i}, \bw_i \rangle + \sum_{i=1}^K \bw_i^\her \underbrace{\Bigg(  \sum_{j=1}^K \bar{\theta}_j |\bar{u}_j|^2 \bh_j \bh_j^\her \Bigg)}_{=\bar{\bm M}} \bw_i,
    \end{aligned}
    %\nonumber 
\end{equation}
\fi
where $\bar{\theta}_i = 1/\overline{\sf MMSE}_i$; 
%$\bar{a}$ denotes a term that does not depend on $\bx$.
``{\rm const.}'' denotes a term irrelevant to $\bx$.
Consider the following majorization bound:
Given $\bm M, \bm N \in \Hbb^n$, with $\bm N \succeq \bm M$, it holds that 
%Let $\bm M \in \Hbb^n$, and let $\bm N \in \Hbb^n$, $\bm N \succeq \bm M$.
\begin{equation}
    \label{eq:quad_maj}
    \bx^\her \bm M \bx \leq \bx^\her \bm N \bx + 2 \langle (\bm M - \bm N)\bar{\bx}, \bx \rangle + \bar{\bx}^\her (\bm N - \bm M) \bar{\bx},
    \nonumber 
\end{equation}
for any $\bx, \bar{\bx} \in \Cbb^n$,
and
equality holds if $\bx = \bar{\bx}$.
Let $\bar{\eta} > 0$ be any constant such that 
\[
    \bar{\eta} \geq \lambda_{\rm max}(\bar{\bm M}).
\]
Then 
%$\bar{\eta} \bI \succeq \bar{\bm M}$, and 
$\psi_{\rm wmmse}$ can be majorized as 
\ifconfver
\begin{equation}
    \begin{aligned}
        & \psi_{\rm wmmse}(\bw|\bar{\bw})  \leq  
        {\rm const.}
        \\
         &
        \quad  
        %{\rm const.} 
        - 2 \sum_{i=1}^K \langle \bar{\bb}_i - (\bar{\bm M} - \bar{\eta} \bI) \bar{\bw}, \bw_i \rangle + \bar{\eta} \sum_{i=1}^K 
        \| \bw_i \|_2^2 
        % \bar{\eta} \| \bw_i \|_2^2  
        \\
        & ~  := \psi_{\rm pg}(\bw|\bar{\bw}).
    \end{aligned}
    \nonumber 
\end{equation}
\else
\begin{equation}
    \begin{aligned}
      \psi_{\rm wmmse}(\bw|\bar{\bw}) & ~ \leq
        {\rm const.}
               - 2 \sum_{i=1}^K \langle \bar{\bb}_i - (\bar{\bm M} - \bar{\eta} \bI) \bar{\bw}, \bw_i \rangle + \bar{\eta} \sum_{i=1}^K 
        \| \bw_i \|_2^2 
        % \bar{\eta} \| \bw_i \|_2^2  
        \\
        & ~  := \psi_{\rm pg}(\bw|\bar{\bw}).
    \end{aligned}
    \nonumber 
\end{equation}
\fi
As a majorant of a majorant, $\psi_{\rm pg}$ is a majorant of $\phi$. 
Consider the MM corresponding to $\psi_{\rm pg}$:
% The corresponding MM takes the form
% {\red [$\eta_k$ instead of $\eta^k$?]}
\begin{align}
     \bw^{k+1}  & \in \argmin_{\bw \in \setW} \, \psi_{\rm pg}(\bw|\bw^k) + \rho(\bw) \nonumber \\
     & = \argmin_{\bw \in \setW} \, \left\| \bw - \frac{1}{\eta_k} ({\bb}^k - ({\bm M}^k - \eta_k \bI) \bw^k) \right\|_2^2 + \frac{1}{\eta_k} \rho(\bw) \nonumber \\
     &  = {\rm prox}_{ (2 \eta_k)^{-1} \rho + \indfn{\setW} } \bigg( \bw^k - \frac{1}{2 \eta_k} \underbrace{ 2(\bm M^k \bw^k -\bb^k )}_{= \bg^k} \bigg)
    \label{eq:pg_wsr_mm+}
\end{align}
where 
$\bb^k = (\bb_1^k,\ldots,\bb_K^k)$;
$\bb_i^k$, $\bm M^k$ and $\eta^k$ equal $\bar{\bb}_i$, $\bar{\bm M}$ and $\bar{\eta}$ for $\bar{\bw}= \bw^k$, resp.; 
\[
{\rm prox}_{\gamma}(\bz) \in \argmin_{\by \in \Cbb^n} \, \tfrac{1}{2} \| \bz - \by \|_2^2 + \gamma(\by)
\]
is the proximal operator of $\gamma$; $\indfn{\setW}$ is the indicator function of $\setW$, with  
$\indfn{\setX}(\bw) = 0$ for $\bw \in \setW$ and $\indfn{\setW}(\bw) = \infty$ for $\bw \notin \setW$.
The MM in \eqref{eq:pg_wsr_mm+} is equivalent to the WSR-MM+ method proposed in \cite{zhang2023discerning}.
The WSR-MM+ iteration \eqref{eq:pg_wsr_mm+} is generally easier to compute than the WMMSE in \eqref{eq:wmmse_method};
for the sum-power constraint case \eqref{eq:sumpow_con}, Eq.~\eqref{eq:pg_wsr_mm+} has a closed-form solution.

There is a connection between WSR-MM+ and the proximal gradient (PG) method.
It was shown in \cite{zhang2023discerning} that
\[
    \bg^k = \nabla \phi(\bx^k).
\]
Consequently, we see from \eqref{eq:pg_wsr_mm+} that WSR-MM+ is identical to a PG method with step size $1/(2 \eta_k)$.

%----------
\subsection{XMMSE}

The second method we want to review is XMMSE \cite{yang2026wmmse}.
Instead of using the log majorization in \eqref{eq:log_jensen2}, it employs
\begin{equation}
    \label{eq:thm_calc}
	\log(1+x) =  \int_0^1 \frac{x}{1+tx} {\rm d}t,
    \quad x > -1,
\end{equation}
which is an outcome of the fundamental theorem of calculus.
%This gives rise to
Using \eqref{eq:thm_calc}, we can write
\begin{equation}
    \log(1+{\sf SINR}_i(\bw)) = \int_0^1 \frac{{\sf SINR}_i(\bw)}{1+t \, {\sf SINR}_i(\bw)} {\rm d}t, 
    \nonumber 
\end{equation}
and it can be shown that 
\ifconfver
\begin{align}
    & \frac{{\sf SINR}_i(\bw)}{1+t \, {\sf SINR}_i(\bw)}
    =  \nonumber  \\
    & \qquad 1 - \min_{u_i \in \Cbb} \underbrace{[ {\sf MSE}_i(\bw,u_i) - (1-t)  |u_i|^2 | \bh_i^\her \bw_i |^2 ]}_{= {\sf MSE}_{i,t}(\bw,u_i)}.
    \nonumber 
\end{align}
\else
\begin{align}
    & \frac{{\sf SINR}_i(\bw)}{1+t \, {\sf SINR}_i(\bw)}
    =    1 - \min_{u_i \in \Cbb} \underbrace{[ {\sf MSE}_i(\bw,u_i) - (1-t)  |u_i|^2 | \bh_i^\her \bw_i |^2 ]}_{= {\sf MSE}_{i,t}(\bw,u_i)}.
    \nonumber 
\end{align}
\fi
The above leads to a majorization 
\begin{equation}
    \begin{aligned}
        \phi(\bw) & \leq \left[ \sum_{i=1}^K \int_0^1 {\sf MSE}_{i,t}(\bw,{\bar u}_{i,t}) {\rm d}t \right] - K := \psi_{\rm xmmse}(\bw|\bar{\bw}),
    \end{aligned} 
    \nonumber 
\end{equation}
where ${\bar u}_{i,t} = \argmin_{u_i \in \Cbb} {\sf MSE}_{i,t}(\bar{\bw},u_i)$.
XMMSE is the MM method with majorant  $\psi_{\rm xmmse}$.
It can be shown that $\psi_{\rm xmmse}(\bw|\bar{\bw})$ is quadratic w.r.t. $\bw$.
For the sum-power constraint case \eqref{eq:sumpow_con}, the MM step can be solved by a line search algorithm which requires $K$ SVD computations; see the review in Appendix~\ref{supp_sec:line_search} for details.
%Section~\ref{supp_sec:line_search} of the supplemental material for details.

%----------
\subsection{Remark}

WMMSE, WSR-MM+ (or PG) and XMMSE are guaranteed to converge to a stationary point of the sum-rate problem \eqref{eq:sum_rate_prob}. 
They are MM methods, and it is known that, under fairly mild assumptions, any limit point of a sequence $\{ \bw^k \}_{k \geq 0}$ generated by an MM method is a stationary point \cite[Theorem~1]{razaviyayn2013unified}.

\section{Rate Function Analysis}
\label{sec:mlops}

%As described in the Introduction, our goal is to analyze the convergence rate of the WMMSE and related methods.
In this section we study the properties of the rate function, which will form the backbone of 
%most of the 
the convergence analysis
%many
theorems to be presented.

\subsection{Summary of the Main Results}
\label{sec:mlops:highlight}

We begin by highlighting the key results.
Let 
\begin{equation}
	\label{eq:sum_mlops}
	\phi(\bx) = - \sum_{i=1}^K \log\left(1 + \frac{\bx^\her \bA_i \bx}{\bx^\her \bB_i \bx + 1} \right),
\end{equation}
where 
%${\rm dom}(\phi) = \Cbb^n$, 
 ${\rm dom}(\phi) = \Cbb^n$, $\bA_i, \bB_i \in \Hbb^n_+$.
% for all $i$. 
The negative sum-rate function in \eqref{eq:sum_rate_prob} is a special case of \eqref{eq:sum_mlops} for which 
\allowdisplaybreaks
\ifconfver
\begin{align}  
    \bA_i & = \frac{1}{\sigma_v^2}
    \begin{bmatrix}
        \bzero & \bzero & \hdots & \overbrace{\hdots}^{i} & \hdots & \hdots & \bzero \\
        \bzero & \ddots & \ddots & & & &  \vdots \\
        \vdots & \ddots & \bzero & \ddots & & & \vdots \\
        \vdots &        & \ddots & \bh_i \bh_i^\her & \ddots  & & \vdots \\
        \vdots &        &        &  \ddots          & \bzero   & \ddots & \vdots \\
        \vdots &        &        &                  &  \ddots  &  \ddots & \bzero \\
        \bzero & \hdots & \hdots & \hdots           & \hdots   & \bzero & \bzero
    \end{bmatrix}
    \nonumber \\ 
    & = \frac{1}{\sigma_v^2} (\be_i \be_i^\her) \otimes (\bh_i \bh_i^\her),
    \label{eq:A_instance}
    \\
    \bB_i & = \frac{1}{\sigma_v^2}
    \begin{bmatrix}
        \bh_i \bh_i^\her & \bzero & \hdots & \overbrace{\hdots}^{i} & \hdots & \hdots & \bzero \\
        \bzero & \ddots & \ddots & & & &  \vdots \\
        \vdots & \ddots & \bh_i \bh_i^\her & \ddots & & & \vdots \\
        \vdots &        & \ddots &  \bzero & \ddots  & & \vdots \\
        \vdots &        &        &  \ddots          & \bh_i \bh_i^\her   & \ddots & \vdots \\
        \vdots &        &        &                  &  \ddots  &  \ddots & \bzero \\
        \bzero & \hdots & \hdots & \hdots           & \hdots   & \bzero & \bh_i \bh_i^\her
    \end{bmatrix}
    \nonumber \\
    & = \frac{1}{\sigma_v^2} (\bI - \be_i \be_i^\her) \otimes ( \bh_i \bh_i^\her).
    \label{eq:B_instance}
\end{align}
\else
\begin{align}  
    \bA_i & = \frac{1}{\sigma_v^2}
    \begin{bmatrix}
        \bzero & \bzero & \hdots & \overbrace{\hdots}^{i} & \hdots & \hdots & \bzero \\
        \bzero & \ddots & \ddots & & & &  \vdots \\
        \vdots & \ddots & \bzero & \ddots & & & \vdots \\
        \vdots &        & \ddots & \bh_i \bh_i^\her & \ddots  & & \vdots \\
        \vdots &        &        &  \ddots          & \bzero   & \ddots & \vdots \\
        \vdots &        &        &                  &  \ddots  &  \ddots & \bzero \\
        \bzero & \hdots & \hdots & \hdots           & \hdots   & \bzero & \bzero
    \end{bmatrix}
      = \frac{1}{\sigma_v^2} (\be_i \be_i^\her) \otimes (\bh_i \bh_i^\her),
    \label{eq:A_instance}
    \\
    \bB_i & = \frac{1}{\sigma_v^2}
    \begin{bmatrix}
        \bh_i \bh_i^\her & \bzero & \hdots & \overbrace{\hdots}^{i} & \hdots & \hdots & \bzero \\
        \bzero & \ddots & \ddots & & & &  \vdots \\
        \vdots & \ddots & \bh_i \bh_i^\her & \ddots & & & \vdots \\
        \vdots &        & \ddots &  \bzero & \ddots  & & \vdots \\
        \vdots &        &        &  \ddots          & \bh_i \bh_i^\her   & \ddots & \vdots \\
        \vdots &        &        &                  &  \ddots  &  \ddots & \bzero \\
        \bzero & \hdots & \hdots & \hdots           & \hdots   & \bzero & \bh_i \bh_i^\her
    \end{bmatrix}
      = \frac{1}{\sigma_v^2} (\bI - \be_i \be_i^\her) \otimes ( \bh_i \bh_i^\her).
    \label{eq:B_instance}
\end{align}
\fi
Let 
\[
	\bC_i = \bA_i + \bB_i,
    \qquad \bC = \bC_1 + \cdots + \bC_K.
\]
%and let $\bC = \bC_1 + \cdots + \bC_K$.
We will use 
\[
	\| \bC^{1/2} \bx \|_2^2 = \bx^\her \bC \bx
\]
as a concise way to write a quadratic form.
Our first main result is as follows.

\begin{Prop}
	\label{prop:lip_sum_mlops}
	The function in \eqref{eq:sum_mlops} has the following properties.
	\begin{enumerate}[(a)]
        \item For all $\bx, \by \in \Cbb^n$,
			$$| \phi(\by) - \phi(\bx) | \leq 2 \sqrt{K} \| \bC^{1/2} (\by - \bx ) \|_2.$$
        \item For all $\bx, \by \in \Cbb^n$,
            \begin{equation}
                | \phi(\by) - \phi(\bx) - \langle \nabla \phi(\bx), \by -\bx \rangle | \leq \| \bC^{1/2} (\by - \bx ) \|_2^2.
                \nonumber
            \end{equation}
		
		\item For all $\bx, \by \in \Cbb^n$,
			$$\| \nabla \phi(\by) - \nabla \phi(\bx) \|_2 \leq 2 \| \bC \|_2^{1/2} \| \bC^{1/2} (\by - \bx ) \|_2.$$
			
	\end{enumerate}
\end{Prop}
The following result is a direct consequence of Proposition~\ref{prop:lip_sum_mlops}.

\begin{Corollary}
    \label{cor:lip_sum_mlops}
    %Consider the function in \eqref{eq:sum_mlops}.
    The function in \eqref{eq:sum_mlops} has the following properties.
    \begin{enumerate}[(a)]
        \item $\phi$ is $2 \sqrt{K} \| \bC \|_2^{1/2}$-Lipschitz continuous; i.e.,
        $$| \phi(\by) - \phi(\bx) | \leq 2 \sqrt{K} \| \bC^{1/2} \|_2  \| \by - \bx  \|_2$$
			for all $\bx, \by \in \Cbb^n$.
        \item $\phi$ has $2 \| \bC \|_2$-Lipschitz continuous gradient; i.e.,
            $$\| \nabla \phi(\by) - \nabla \phi(\bx) \|_2 \leq 2 \| \bC \|_2 \| \by - \bx  \|_2$$
			for all $\bx, \by \in \Cbb^n$.
    \end{enumerate}
\end{Corollary}
Corollary~\ref{cor:lip_sum_mlops} is sufficient 
%to solve the convergence problem in 
in part one of this paper, while Proposition~\ref{prop:lip_sum_mlops} will be crucial in part two.
Proposition~\ref{prop:lip_sum_mlops} shows that the function in \eqref{eq:sum_mlops} possesses some kind of ``$\bC$-quadratically generalized'' Lipschitz continuity properties---which is intriguing and was not noticed in the literature to the best of our knowledge.

Our second main result is as follows.
\begin{Prop}
    \label{prop:wmmse_maj_sum_mlops}
    The function in \eqref{eq:sum_mlops} has a majorization  bound 
        \begin{align}
			\phi(\by) & \leq \phi(\bx) + \langle \nabla \phi(\bx), \by - \bx \rangle + \| \bS(\bx)^{1/2} ( \by - \bx ) \|_2^2 
            \nonumber \\
			& := \psi(\by|\bx)
            \label{eq:prop2:psi}
	   \end{align}
    for all $\bx, \by \in \Cbb^n$, where $\bS(\bx) \in \Hbb_+^n$ is any matrix such that 
    \begin{align}
        \bS(\bx) & \succeq \bT(\bx) := \sum_{i=1}^K ( \alpha_i(\bx) \bA_i + \beta_i(\bx) \bB_i ),
        \nonumber \\
		\beta_i(\bx) & = \frac{1}{\bx^\her \bB_i \bx + 1} - \frac{1}{\bx^\her \bC_i \bx + 1} \in [0,1],
        \label{eq:beta_i}
        %\nonumber 
        \\
        \alpha_i(\bx) & = \frac{1}{\bx^\her \bA_i \bx} \log\left(1 + \frac{\bx^\her \bA_i \bx}{\bx^\her \bB_i \bx + 1} \right)  - \frac{1}{1+ \bx^\her \bC_i \bx } 
        %\nonumber \\
    %& 
    \in [0,\beta_i(\bx)]. 
    \label{eq:alpha_i}
    %\nonumber 
    \end{align}
    In particular, 
    \begin{enumerate}[(a)]
       % \item     $\psi$ is a majorant of $\phi$;
        \item if $\bS(\bx) = \bT(\bx)$, then $\psi$ equals the XMMSE majorant (or the majorant derived from the XMMSE method can be alternately represented by the $\psi$ in \eqref{eq:prop2:psi});
        \item if $\bS(\bx) = \sum_{i=1}^K \beta_i (\bx) \bC_i$, then $\psi$ equals the WMMSE majorant;
        \item if $\bS(\bx) = \eta(\bx) \bI$ with $\eta(\bx) \geq  \lambda_{\rm max}(\sum_{i=1}^K \beta_i (\bx) \bC_i)$, then $\psi$ equals the WSR-MM+ majorant.
    \end{enumerate}

\end{Prop}

Proposition~\ref{prop:wmmse_maj_sum_mlops} reveals that WMMSE, XMMSE and WSR-MM+ (or PG) can be viewed as first-order methods of the same kind.
%They share the same majorant structures, and their majorants are reminiscent of 
Their majorants share the same structures, and they resemble
surrogate functions in first-order optimization \cite{mairal2013optimization,beck2017first,bonettini2016variable}.

Readers may jump to the next section if they are more interested in the application of the above results.
% to convergence analysis.
The above results are shown by a careful analysis of the following {\em minus log-one-plus-SINR} (MLOPS) function
\begin{equation}
	\label{eq:mlops}
	\varphi(\bx) = - \log\left(1 + \frac{\bx^\her \bA \bx}{\bx^\her \bB \bx + 1} \right),
\end{equation}
where ${\rm dom}(\varphi) = \Cbb^n$, $\bA, \bB \in \Hbb^n_+$. 
The following subsections will revolve around analysis of the MLOPS function.
As a slight abuse of notation, we will denote 
\[
\bC = \bA + \bB.
\]

%----------
\subsection{Derivative and Lipschitz Continuity of MLOPS}

First we examine the Lipschitz continuity of the function.
\begin{Lemma}
	\label{lem:mlops_lip}
	The MLOPS function in \eqref{eq:mlops} satisfies
		$$| \varphi(\by) - \varphi(\bx) | \leq 2 \| \bC^{1/2} (\by - \bx ) \|_2$$
	for all $\bx, \by \in \Cbb^n$.
\end{Lemma}
The proof of this lemma is shown in Appendix~\ref{sec:proof:lem:mlops_lip}.
% Section~\ref{sec:proof:lem:mlops_lip} of the supplemental material.
Let us give some insight.
We can write 
\begin{equation}
	\label{eq:mlops_diff_lcqf}
	\begin{aligned}
	\varphi(\bx) & = -  \log\left(\frac{\bx^\her \bB \bx + 1 + \bx^\her \bA \bx}{\bx^\her \bB \bx + 1} \right) \\
	& = \underbrace{\log( \bx^\her \bB \bx + 1 )}_{=\varphi_B(\bx)} - \underbrace{\log( \bx^\her \bC \bx + 1 )}_{=\varphi_C(\bx)}.
	\end{aligned}
\end{equation}
Consider
$\varphi_C$. The gradient of $\varphi_C$ is 
\begin{equation}
	\label{eq:mlops_lcqf_grad}
	\nabla \varphi_C(\bx) = \frac{2}{\bx^\her \bC \bx + 1 } \bC \bx = \frac{2}{\| \bC^{1/2} \bx \|_2^2 + 1 } \bC \bx.
\end{equation} 
Then
\[
	\| \nabla \varphi_C(\bx)  \|_2 = \frac{ 2 \| \bC \bx \|_2 }{\| \bC^{1/2} \bx \|_2^2 + 1 }  \leq \frac{2 \| \bC^{1/2} \|_2 \| \bC^{1/2} \bx \|_2 }{\| \bC^{1/2} \bx \|_2^2 + 1 }. 
\]
One can verify that 
$\sqrt{c}/(c+1) \leq 1/2$ for all $c \geq 0$.
%Consequently,
Hence,
\[
	\| \nabla \varphi_C(\bx)  \|_2 \leq \| \bC^{1/2} \|_2 = \| \bC \|_2^{1/2}.
\]
The above equation reveals that the gradient of $\varphi_C$ is bounded, which implies that $\varphi_C$ is Lipschitz continuous.
%as a basic result of Lipschitz continuous functions.
Lemma~\ref{lem:mlops_lip} is shown by similar derivations.

\subsection{Hessian and a Lower Bound of MLOPS}
\label{sec:mlops:hess}

Second we study the Hessian of $\varphi$.
It is easier to start with the real-domain case.
\begin{Lemma}
	\label{lem:mlops_hess}
	Consider the real-domain case of the MLOPS function in \eqref{eq:mlops}, i.e., ${\rm dom}(\varphi) = \Rbb^n$, $\bA, \bB \in  \Sbb^n_+$. 
    We have
	$$ \nabla^2 \varphi(\bx) \succeq -2 \bC \text{~~for all $\bx \in \Rbb^n$.}$$
\end{Lemma}
The proof of this lemma is given in Appendix~\ref{sec:proof:lem:mlops_hess}.
%Section~\ref{sec:proof:lem:mlops_hess} of the supplemental material.
To illustrate the proof idea, consider the Hessian of $\varphi_C$ in the real-domain case.
It can be shown that 
\[
	\nabla^2 \varphi_C(\bx) =  \frac{2}{\| \bC^{1/2} \bx \|_2^2 + 1 } \bC - \frac{4}{(\| \bC^{1/2} \bx \|_2^2 + 1 )^2} \bC \bx \bx^\top \bC. 
\]
Let $\bz = \bC^{1/2} \bx$.
Since $\bz \bz^\top \preceq \| \bz \|_2^2 \bI$, we have
\begin{equation}
    \label{eq:mlops_hess_sketch1}
    \bC \bx \bx^\top \bC = \bC^{1/2} \bz \bz^\top \bC^{1/2} \preceq \| \bz \|_2^2 \bC,
\end{equation}
Applying  \eqref{eq:mlops_hess_sketch1} and $\bC \succeq \bzero$ to $\nabla^2 \varphi_C$ gives
\begin{align*}
	\nabla^2 \varphi_C(\bx) & \succeq  - \frac{4 \| \bC^{1/2}\bx \|_2^2}{ (\| \bC^{1/2}\bx \|_2^2 + 1)^2 } \bC.
\end{align*}
It can be verified that $c/(c+1)^2 \leq 1/4$ for $c \geq 0$. Hence,
\[
	\nabla^2 \varphi_C(\bx) \succeq - \bC.
\]
On the other hand, 
\[
	\nabla^2 \varphi_C(\bx) \preceq \frac{2}{\| \bC^{1/2} \bx \|_2^2 + 1 } \bC \preceq 2 \bC.
\]
It follows that
\[
    -\bC \preceq \nabla^2 \varphi_C(\bx) \preceq 2\bC.
\]
Similarly, we have $-\bB \preceq \nabla^2 \varphi_B(\bx) \preceq 2\bB$.
This gives rise to
\[
	\nabla^2 \varphi(\bx)  = \nabla^2 \varphi_B(\bx) - \nabla^2 \varphi_C(\bx) \succeq -\bB - 2\bC \succeq - 3 \bC.
\]
The proof of Lemma~\ref{lem:mlops_hess} is a more careful version of the above.

We are interested in using 
Lemma~\ref{lem:mlops_hess} to derive a lower bound.
Let us continue with 
the real-domain case.
Since $\varphi$ is twice differentiable, by the Taylor theorem we have 
\[
	\varphi(\by) = \varphi(\bx) + \langle \nabla \varphi(\bx), \by - \bx \rangle + \tfrac{1}{2} (\by - \bx)^\top \nabla^2 \varphi(\bz) (\by - \bx),
\]
for some $\bz = \bx + t(\by -\bx)$, $t \in [0,1]$.
Applying Lemma~\ref{lem:mlops_hess} to the above equation gives a lower bound
\begin{equation} \label{eq:mlops_lb_real}
	\varphi(\by) \geq  \varphi(\bx) + \langle \nabla \varphi(\bx), \by - \bx \rangle - \| \bC^{1/2}(\by -\bx ) \|_2^2.
%	\nonumber 
\end{equation}
%In fact, by 
By a complex-to-real conversion, the same result can be shown for the complex-domain $\varphi$.
\begin{Lemma}
	\label{lem:mlops_lb}
	The MLOPS function in \eqref{eq:mlops} has a lower bound
	$$ \varphi(\by) \geq \varphi(\bx) + \langle \nabla \varphi(\bx), \by - \bx \rangle -  \| \bC^{1/2} (\by - \bx ) \|_2^2$$
	for all $\bx, \by \in \Cbb^n$.
\end{Lemma}
The proof details are relegated to Appendix~\ref{sec:proof:lem:mlops_lb}.
% Section~\ref{sec:proof:lem:mlops_lb} of the supplemental material.

%----------
\subsection{WMMSE Majorization of MLOPS} 

We turn our interest to upper bounds.
Consider
\begin{equation}
	\label{eq:mlops_q}
	q(\bx,\bu) = (1+ \bx^\her \bC \bx )\| \bu \|_2^2 - 2 \langle \bu, \bF^\her \bx \rangle + 1,
\end{equation}
where $\bF \in \Cbb^{n \times l}$ is any matrix such that $\bF \bF^\her = \bA$.
%For example, for 
For
the sum-rate case in \eqref{eq:A_instance}--\eqref{eq:B_instance}, we choose $\bF = \sigma_v^{-1} (\be_i \otimes \bh_i)$.
Let 
\[
	q_{\rm min}(\bx) = \inf_{\bu \in \Cbb^l} q(\bx,\bu).
\]
The function $q(\bx,\bu)$ is convex quadratic w.r.t. $\bu$, and the problem in the above equation has a unique solution
\begin{equation}
	\label{eq:mlops_q_u_sol}
	\bu^\star(\bx) = \frac{1}{1+ \bx^\her \bC \bx} \bF^\her \bx.
\end{equation}
Putting \eqref{eq:mlops_q_u_sol} into \eqref{eq:mlops_q} gives
\begin{equation}
	\label{eq:mlops_qmin_id}
	\begin{aligned}
		q_{\rm min}(\bx) & = 1 - \frac{\bx^\her \bF \bF^\her \bx}{1+ \bx^\her \bC \bx}
			=  \frac{\bx^\her \bB \bx + 1}{\bx^\her \bC \bx + 1},
	\end{aligned}
\end{equation}
%note that $q_{\rm min}(\bx) > 0$ for all $\bx \in \Cbb^n$.
and we see that 
\begin{equation}
	\label{eq:mlops_log_qmin}
	\log( q_{\rm min}(\bx) ) = \varphi(\bx).
	\nonumber 
\end{equation}
%The above equation can be used to derive a upper bound of $\varphi$.
By the log majorization in \eqref{eq:log_jensen2},
we can further write 
\begin{equation}
	\label{eq:wmmse_psi}
	\begin{aligned}
		\varphi(\by) & \leq \varphi(\bx) + \frac{q_{\rm min}(\by)}{q_{\rm min}(\bx)} - 1 \\
		& \leq \varphi(\bx) + \frac{q(\by,\bu^\star(\bx))}{q_{\rm min}(\bx)} - 1 \\
		& := \psi(\by|\bx)
	\end{aligned}
\end{equation}
for any $\bx,\by \in \Cbb^n$.
Also, since $\psi(\bx|\bx) =  \varphi(\bx)$,
this $\psi$ is a majorant of $\varphi$ .
This majorant follows the same derivations as the WMMSE in \eqref{eq:wmmse_mm_step}:
the same log majorization is used;
\eqref{eq:mlops_qmin_id} is an extension of the MMSE-SINR identity \eqref{eq:mmse_sinr_id}.
We will call the $\psi$ in \eqref{eq:wmmse_psi} the WMMSE majorant of $\varphi$.

The WMMSE majorant $\psi$ has an alternate form.
Consider the following result.

\begin{Lemma}
	\label{lem:maj_grad}
	Let $\varphi: \Cbb^n \rightarrow \Rbb$ and $\psi: \Cbb^n \rightarrow \Rbb$ be any differentiable functions.
	If $\varphi(\bx) \leq \psi(\bx)$ for all $\bx \in \Cbb^n$ and there exists a point $\bar{\bx} \in \Cbb^n$ such that $\varphi(\bar{\bx}) = \psi(\bar{\bx})$, then 
		\begin{equation}
			\label{eq:lem_maj_grad_1}
			\nabla \varphi(\bar{\bx}) = \nabla \psi(\bar{\bx}).
		\end{equation}  
	In addition, if $\psi$ is quadratic, i.e.,
		$$ \psi(\bx) = p + \langle \bq, \bx \rangle + \tfrac{1}{2} \bx^\her \bR \bx $$
	for some $p \in \Rbb, \bq \in \Cbb^n, \bR \in \Hbb^n$, then $\psi$ can be equivalently written as 
		\begin{equation}
			\label{eq:lem_maj_grad_2}
			\psi(\bx) = \varphi(\bar{\bx}) + \langle \nabla \varphi(\bar{\bx}), \bx - \bar{\bx} \rangle +  \tfrac{1}{2} \| \bR^{1/2} (\bx - \bar{\bx} ) \|_2^2
		\end{equation}
\end{Lemma}
Eq.~\eqref{eq:lem_maj_grad_1} is a known result \cite[Proposition~1]{razaviyayn2013unified},
while \eqref{eq:lem_maj_grad_2} is a consequence of \eqref{eq:lem_maj_grad_1}.
The proof of Lemma~\ref{lem:maj_grad} is given in Appendix~\ref{sec:proof:lem:maj_grad}.
% Section~\ref{sec:proof:lem:maj_grad} of the supplemental material.
%Lemma~\ref{lem:maj_grad} is applicable to the WMMSE majorant.
We see from \eqref{eq:wmmse_psi} and \eqref{eq:mlops_q} that $\psi(\by|\bx)$ is quadratic w.r.t. $\by$.
In particular, the quadratic term of $\psi(\by|\bx)$ equals 
\[
	\frac{\| \bu^\star(\bx) \|_2^2}{q_{\rm min}(\bx)} \by^\her \bC \by.
\]
Also, from \eqref{eq:mlops_q_u_sol} and \eqref{eq:mlops_qmin_id}, 
\begin{equation}
	\label{eq:beta}
	\begin{aligned} 
	\beta(\bx) & := \frac{\| \bu^\star(\bx) \|_2^2}{q_{\rm min}(\bx)} 
		= \frac{\bx^\her \bC \bx+1}{\bx^\her \bB \bx+1} \frac{\bx^\her \bA \bx}{(\bx^\her \bC \bx+1)^2} \\
		& = \frac{1}{\bx^\her \bB \bx+1} - \frac{1}{\bx^\her \bC \bx+1}.
	\end{aligned}
\end{equation}
By applying Lemma~\ref{lem:maj_grad} to $\psi$, we arrive at the following result.

\begin{Lemma}
	\label{lem:mlops_maj}
	The WMMSE majorant $\psi$ in \eqref{eq:wmmse_psi} of the MLOPS function in \eqref{eq:mlops}
	is equivalent to 
		\[
			\psi(\by|\bx) = \varphi(\bx) + \langle \nabla \varphi(\bx), \by - \bx \rangle +  \beta(\bx) \| \bC^{1/2} (\by - \bx ) \|_2^2
		\]
	for any $\bx, \by \in \Cbb^n$, where $\beta(\bx) \in [0,1]$ is given by \eqref{eq:beta}.
\end{Lemma}

%----------
\subsection{XMMSE Majorization of MLOPS}

We 
can also 
follow the XMMSE method to derive a majorant of $\varphi$.
Applying \eqref{eq:thm_calc} to $\varphi$, one can show that
\begin{equation}
	\varphi(\bx) = - \int_0^1 \frac{\bx^\her \bA \bx}{t \bx^\her \bA \bx + \bx^\her \bB \bx + 1} {\rm d}t.
\end{equation}
Let 
\begin{equation}
	\label{eq:mlops_q_x}
	q_t(\bx,\bu) = (1+ t \bx^\her \bA \bx + \bx^\her \bB \bx )\| \bu \|_2^2 - 2 \langle \bu, \bF^\her \bx \rangle.
	%\nonumber 
\end{equation}
It can be shown that 
\begin{equation}
	q_t^{\rm min}(\bx) = \inf_{\bu \in \Cbb^l} q_t(\bx,\bu) = - \frac{\bx^\her \bA \bx}{ 1+ t \bx^\her \bA \bx + \bx^\her \bB \bx }.
	\nonumber 
\end{equation}
In particular, the infimum is attained when $\bu$ equals 
\begin{equation}
	\bu^\star_t(\bx) = \frac{1}{1+ t \bx^\her \bA \bx + \bx^\her \bB \bx} \bF^\her \bx.
	\nonumber 
\end{equation}
This leads to 
\[
	\varphi(\bx) = \int_0^1 q_t^{\rm min}(\bx) {\rm d}t,
\]
and subsequently
\begin{equation}
	\label{eq:xmmse_psi}
	\begin{aligned}
		\varphi(\by) & \leq \int_0^1 q_t(\by,\bu^\star_t(\bx)) {\rm d}t
		 := \psi(\by|\bx).
	\end{aligned}
\end{equation}
We will call the above $\psi$ the XMMSE majorant of $\varphi$.

As with the WMMSE majorant, the XMMSE majorant has an alternative form.
Since each 
%$q_t(\by,\bu^\star_t(\bx))$ 
$q_t(\by,\bu)$ is quadratic w.r.t. $\by$, $\psi(\by|\bx)$
%---as an average of different $q_t(\by,\bu)$'s---
is also quadratic w.r.t. $\by$.
Hence, by Lemma~\ref{lem:maj_grad},  $\psi(\by|\bx)$ can be rewritten as \eqref{eq:lem_maj_grad_2}.
The issue that remains is to 
determine
$\bR$.
This is done in Appendix \ref{sec:proof:lem:mlops_maj_x}, and the result is as follows.
%Section \ref{sec:proof:lem:mlops_maj_x} of the supplemental material, and the result is as follows.

\begin{Lemma}
	\label{lem:mlops_maj_x}
	Consider the XMMSE majorant $\psi$ in \eqref{eq:xmmse_psi} of the MLOPS function in \eqref{eq:mlops}.
	%The function $\psi$ 
	It
	is equivalent to 
\ifconfver
	\[
		\begin{aligned} 
			\psi(\by|\bx) & = \varphi(\bx) + \langle \nabla \varphi(\bx), \by - \bx \rangle +  \alpha(\bx) \| \bA^{1/2} (\by - \bx ) \|_2^2 \\
			& + \beta(\bx) \| \bB^{1/2} (\by - \bx ) \|_2^2
		\end{aligned}
	\]
\else
	\[
		\begin{aligned} 
			\psi(\by|\bx) & = \varphi(\bx) + \langle \nabla \varphi(\bx), \by - \bx \rangle +  \alpha(\bx) \| \bA^{1/2} (\by - \bx ) \|_2^2   + \beta(\bx) \| \bB^{1/2} (\by - \bx ) \|_2^2
		\end{aligned}
	\]
\fi
	for any $\bx, \by \in \Cbb^n$, where $\beta(\bx) \in [0,1]$ is given by \eqref{eq:beta};
%	$\alpha(\bx) = 0$ if $\bx^\her \bA \bx = 0$ and 
	\begin{equation}
		\alpha(\bx) = - \frac{\varphi(\bx)}{\bx^\her \bA \bx}  - \frac{1}{1+ \bx^\her \bC \bx } \in [0,\beta(\bx)].
		\nonumber 
	\end{equation}
%	if $\bx^\her \bA \bx \neq 0$.
\end{Lemma}

%----------
\subsection{Sum of MLOPS and Proof of Propositions~\ref{prop:lip_sum_mlops} and \ref{prop:wmmse_maj_sum_mlops}}
\label{sec:mlops:sum}

We close by showing the results in the beginning of this section.
The sum-MLOPS function in \eqref{eq:sum_mlops} can be written as
\[
	\phi(\bx) = \sum_{i=1}^K \varphi_i(\bx),
\]
where each $\varphi_i$ is a MLOPS function with $\bA = \bA_i$, $\bB = \bB_i$.

\subsubsection{Proof of Proposition~\ref{prop:lip_sum_mlops}.(a)}
By Lemma~\ref{lem:mlops_lip},
\begin{equation}
%	\label{eq:temp_lip_sum_mlops}
	\begin{aligned}
		 | \phi(\by) - \phi(\bx) |  & \leq \sum_{i=1}^K | \varphi_i(\by) - \varphi_i(\bx) | \\
         & \leq  \sum_{i=1}^K 2 \| \bC_i^{1/2} (\by - \bx ) \|_2 \\
		& \leq 2 \sqrt{K} \left( \sum_{i=1}^K \| \bC_i^{1/2} (\by - \bx ) \|_2^2 \right)^{1/2} \\
		& = 2 \sqrt{K} \left(  \sum_{i=1}^K (\by - \bx)^\her \bC_i (\by - \bx ) \right)^{1/2} \\
		& = 2 \sqrt{K} \| \bC^{1/2} (\by - \bx ) \|_2,
	\end{aligned} 
	\nonumber 
\end{equation}
where $\bC = \bC_1 + \cdots + \bC_K$.

\subsubsection{Proof of Proposition~\ref{prop:lip_sum_mlops}.(b)}

Let $\psi_i$ denote the WMMSE majorant \eqref{eq:wmmse_psi} of $\varphi_i$.
%,
%and let $\psi = \sum_{i=1}^K \psi_i$. 
By Lemma~\ref{lem:mlops_maj},
\begin{align*}
    \varphi_i(\by) & \leq \psi_i(\by|\bx) \\
    & \leq \varphi_i(\bx) + \langle \nabla \varphi_i(\bx),\by-\bx \rangle + \| \bC^{1/2}_i (\by-\bx) \|_2^2.
    %\nonumber
\end{align*}
Summing the above equation for all $i$ gives
\begin{align*}
    \phi(\by) 
    & \leq \phi(\bx) + \langle \nabla \phi(\bx),\by-\bx \rangle + \| \bC^{1/2} (\by-\bx) \|_2^2.
    %\nonumber
\end{align*}
Also, applying Lemma~\ref{lem:mlops_lb} to $\varphi_i$ gives
\begin{align*}
    \varphi_i(\by) & \geq  \varphi_i(\bx) + \langle \nabla \varphi_i(\bx),\by-\bx \rangle - \| \bC^{1/2}_i (\by-\bx) \|_2^2,
    %\nonumber
\end{align*}
and summing the above equation for all $i$ leads to 
\begin{align*}
    \phi(\by) 
    & \geq \phi(\bx) + \langle \nabla \phi(\bx),\by-\bx \rangle - \| \bC^{1/2} (\by-\bx) \|_2^2.
    %\nonumber
\end{align*}
It follows that 
\begin{equation}
    | \phi(\by) - \phi(\bx) - \langle \nabla \phi(\bx), \by -\bx \rangle | \leq \| \bC^{1/2} (\by - \bx ) \|_2^2.
    \label{eq:prop2_temp1}
    %\nonumber
\end{equation}

\subsubsection{Proof of Proposition~\ref{prop:lip_sum_mlops}.(c)}

Consider the result below.
\begin{Lemma}
	\label{lem:ext_lip_grad}
	Let $\varphi: \Cbb^n \rightarrow \Rbb$ be any differentiable function.
	If there exists a matrix $\bR \in \Hbb^n_+$ such that 
		$$ | \varphi(\by) - \varphi(\bx) - \langle \nabla \varphi(\bx), \by - \bx \rangle | \leq \tfrac{1}{2} \| \bR^{1/2} (\by - \bx ) \|_2^2 $$
	for all $\bx, \by \in \Cbb^n$, then
		$$ \|  \nabla \varphi(\by) - \nabla \varphi(\bx) \|_2 \leq \| \bR \|_2^{1/2} \| \bR^{1/2} (\by - \bx ) \|_2$$
	for all $\bx, \by \in \Cbb^n$. 
    %{\red [hmm change $\varphi$ to $\phi$? {\purple \{ hmm I give up. if not broken why fix it \}}]}
\end{Lemma}
Lemma~\ref{lem:ext_lip_grad} is an extension of \cite{4264948}, and the proof is shown in  Appendix \ref{sec:proof:lem:ext_lip_grad}.
% Section~\ref{sec:proof:lem:ext_lip_grad} of the supplemental material.
Applying Lemma~\ref{lem:ext_lip_grad} to \eqref{eq:prop2_temp1}, with $\bR= 2 \bC$, we obtain the desired result 
$$\| \nabla \phi(\by) - \nabla \phi(\bx) \|_2 \leq 2 \| \bC \|_2^{1/2} \| \bC^{1/2} (\by - \bx ) \|_2.$$

\subsubsection{Proof of Proposition~\ref{prop:wmmse_maj_sum_mlops}}

The proof is a straightforward extension of Lemmas~\ref{lem:mlops_maj} and \ref{lem:mlops_maj_x} and follows the same proof routine as above. We omit the details for brevity.

%--------------------------------------------------
\section{Convergence Rate Analysis of the WMMSE-Based Scheme}
\label{sec:conv_ana}

In this section we use the rate function analysis in the last section to study the convergence rate of the WMMSE and related methods. 

\subsection{A General Inexact Majorization-Minimization Framework}

We first derive a convergence rate result for a general inexact MM framework.
Let
\begin{equation} \label{eq:prob_gen_mm}
    \min_{\bx} \, f(\bx) \quad \text{s.t. ~ $\bx \in \setX$}, 
\end{equation}
where $f: \Rbb^n \rightarrow \Rbb$ is directionally differentiable;
$\setX \subseteq \Rbb^n$ is non-empty and convex.
We assume that problem~\eqref{eq:prob_gen_mm} has an optimal solution, denoted by $\bx^\star$.
Let $g(\cdot|\cdot): \Rbb^n \times \Rbb^n \rightarrow \Rbb$ be a majorant of $f$.
%on $\setX$. 
We consider an inexact MM scheme
\begin{equation} \label{eq:gen_mm}
    \bx^{k+1} \approx \argmin_{\bx \in \setX} \, g(\bx|\bx^k), \quad k=0,1,2,\ldots,
\end{equation}
where $\bx^{k+1}$ is an approximate solution to the above problem. 
By definition, a point $\hat{\bx} \in \setX$ is  a stationary point of problem~\eqref{eq:prob_gen_mm} if 
\[
	f'(\hat{\bx};\bx- \hat{\bx}) \geq 0, \text{\quad for all $\bx \in \setX \setminus \{ \hat{\bx} \}$.}
\]
It is useful to define a near-stationarity measure.
We say that $\hat{\bx} \in \setX$ is an $\epsilon$-stationary point of problem~\eqref{eq:prob_gen_mm} if 
\begin{equation}
    \label{eq:eps_stat_def}
    \begin{aligned}
    & f'\left(\hat{\bx}; \frac{\bx- \hat{\bx}}{\| \bx- \hat{\bx} \|_2} \right) =   \frac{f'(\hat{\bx} ;\bx- \hat{\bx})}{\| \bx- \hat{\bx} \|_2}  \geq -\epsilon
    %\\
    %& \qquad \qquad \qquad \qquad \qquad \qquad \qquad  \text{for all$~ \bx \in \setX \setminus \{ \hat{\bx} \}$}.
    \end{aligned}
    %\nonumber 
\end{equation}
for all $\bx \in \setX \setminus \{ \hat{\bx} \}$.
%{\red \sout{a similar stationary measure was employed in \cite{mairal2013optimization}.}}
To give some insight, if $\hat{\bx}$ is an interior point of $\setX$ and $f$ is differentiable at $\hat{\bx}$, then \eqref{eq:eps_stat_def} becomes $\| \nabla f(\hat{\bx}) \|_2 \leq \epsilon$.
For notational convenience, define 
\begin{equation}
    \label{eq:stat_s}
    s(\hat{\bx}) = \sup_{\bx \in \setX \setminus \{ \hat{\bx} \}} - \frac{f'(\hat{\bx};\bx-\hat{\bx})}{\| \bx-\hat{\bx} \|_2},
    \quad \text{for $\hat{\bx} \in \setX$.}
\end{equation}
%In particular,
If $s(\hat{\bx}) \leq \epsilon$ for some $\epsilon \geq 0$, then $\hat{\bx}$ is an $\epsilon$-stationary point of problem~\eqref{eq:prob_gen_mm}. %according to the definition in \eqref{eq:eps_stat_def}.
Also, for notational clarity, let $g_{\bx}: \Rbb^n \rightarrow \Rbb$ be defined as $g_{\bx}(\by) = g(\by|\bx)$.
%, where $\bx \in \setX$ is given.
We extend Mairal's asymptotic MM convergence proof \cite[Proposition~2.1]{mairal2013optimization} to the non-asymptotic inexact settings.
%The result is as follows.
\begin{Prop}
    \label{prop:gen_mm_conv}
    Consider 
    %the above-described problem setting of 
    the inexact MM scheme~\eqref{eq:gen_mm} for problem~\eqref{eq:prob_gen_mm}.
    If
    \begin{enumerate}[(a)]
%        \item $g$ is a majorant of $f$ on $\Rbb^n$ (not just on $\setX$);
        \item given any $\bar{\bx} \in \setX$, $\bg_{\bar{\bx}}$ is directionally differentiable;
        \item
        given any $\bar{\bx} \in \setX$, the error $h_{\bar{\bx}}(\bx):= g(\bx|\bar{\bx}) - f(\bx)$ is differentiable and has $L_h$-Lipschitz continuous gradient;
        \item $\bx^{k+1}$ is an $\varepsilon_{k+1}$-stationary point of the problem in \eqref{eq:gen_mm};
        \item $g(\bx^{k+1}|\bx^k) \leq g(\bx^k|\bx^k) = f(\bx^k)$,
    \end{enumerate}
    then 
    \begin{equation}
        \min_{k=1,\ldots,T} s(\bx^{k}) \leq 
        \sqrt{\frac{2 L_h (f(\bx^0) - f(\bx^\star))}{T}} + \frac{\sum_{k=1}^T \varepsilon_k}{T}.
        \nonumber 
    \end{equation}
\end{Prop}
The proof of Proposition~\ref{prop:gen_mm_conv} is shown in Appendix~\ref{sec:proof:prop:gen_mm_conv}.
%Section~\ref{sec:proof:prop:gen_mm_conv} of the supplemental material.
%Note that 
Assumption (d) is reasonable since we often seek an iterate $\bx^{k+1}$ that 
%is better than, or as good as, 
gives better results than
the last iterate $\bx^k$.

\subsection{Application to the Sum-MLOPS and Sum-Rate Problems}
\label{sec:main_result_app}

We are ready to address the question of the convergence rate of the WMMSE and related methods.
Let
\begin{equation}
    \label{eq:sum_mlops_for_thm}
    f(\bx) = \underbrace{\left[  -\sum_{i=1}^K \log \left( 1 + \frac{\bx^\her \bA_i \bx}{\bx^\her \bB_i \bx + 1} \right) \right]}_{=\phi(\bx)} + \rho(\bx),
\end{equation}
where 
$\phi: \Cbb^n \rightarrow \Rbb$ is the sum-MLOPS function  \eqref{eq:sum_mlops} analyzed in the last section;
$\rho: \Cbb^n \rightarrow \Rbb$ is directionally differentiable.
Following Proposition~\ref{prop:wmmse_maj_sum_mlops}, we consider the following majorant of $f$
\begin{align}
        \label{eq:maj_for_thm}
        g(\by|\bx) & = \psi(\by|\bx) +  \rho(\by), 
\end{align}
where $\psi$ is the majorant of $\phi$ in \eqref{eq:prop2:psi}. 
Let us recall its expression
\begin{align}
        \label{eq:psi_wmmse_family}
        \psi(\by|\bx) & = \phi(\bx) +  \langle \nabla \phi(\bx),\by -\bx \rangle +  \| \bS(\bx)^{1/2} (\by-\bx) \|_2^2
        %\nonumber
\end{align}
where 
$\psi$ is a majorant if  $\bS(\bx) \succeq \bT(\bx)$,
%$\bS(\bx)$ is any matrix that satisfies $\bS(\bx) \succeq \bT(\bx)$,
\[
\bT(\bx) = \sum_{i=1}^K ( \alpha_i(\bx) \bA_i + \beta_i(\bx) \bB_i ),
\]
and $\alpha_i(\bx) \in [0,\beta_i(\bx)]$ and $\beta_i(\bx) \in [0,1]$ are given by \eqref{eq:alpha_i} and \eqref{eq:beta_i}, resp.
We assume that $\bS(\bx)$ satisfies  
\begin{equation}
    \label{eq:R_relate}
    \text{either $\bT(\bx) \preceq \bS(\bx) \preceq \bC$, or $\bT(\bx) \preceq \bS(\bx) \preceq \| \bC \|_2 \bI$.}  
    %\nonumber
\end{equation}
For convenience, the class of functions $\psi$ satisfying \eqref{eq:psi_wmmse_family} and \eqref{eq:R_relate} will be called {\em the WMMSE-based majorant family}, and the class of MM methods under the WMMSE-based majorant family 
%will be called
{\em the WMMSE-based scheme.}
Recall the following.
\begin{enumerate}[1.]
    \item (Proposition~\ref{prop:wmmse_maj_sum_mlops}.(a)) XMMSE chooses
    $$
    \bS(\bx)
    = \bT(\bx). 
    %= \sum_{i=1}^K ( \alpha_i(\bx) \bA_i + \beta_i(\bx) \bB_i ),
    $$
 
    \item (Proposition~\ref{prop:wmmse_maj_sum_mlops}.(b)) WMMSE chooses 
    \begin{equation}
    \label{eq:R_wmmse}
    \bS(\bx)
    = \sum_{i=1}^K  \beta_i(\bx) \bC_i.
    \end{equation}
    It is easy to see that $\bT(\bx) \preceq \bS(\bx) \preceq \bC$.

    \item  WSR-MM+ considers 
    \begin{equation}
        \label{eq:R_pg}
        \bS(\bx) 
    = \eta(\bx) \bI, \quad \eta(\bx) \geq \lambda_{\rm max}( \textstyle \sum_{i=1}^K  \beta_i(\bx) \bC_i ).
    \end{equation}
    The corresponding MM is equivalent to a PG
    \begin{equation}
    \bx^{k+1} \in  {\rm prox}_{\gamma_k \rho + \indfn{\setX}}( \bx^k - \gamma_k  \nabla \phi(\bx^k) ),
    \nonumber 
    \end{equation}
    with step size $\gamma_k = 1/(2\eta(\bx^k))$.
    If $\eta(\bx)$ also satisfies 
    \begin{equation}
        \label{eq:R_pg_2}
        \eta(\bx) \leq \| \bC \|_2,
    \end{equation}
    then it can be shown that the second equation of \eqref{eq:R_relate} is satisfied.
    We propose the following step-size selection
    \begin{equation}
        \label{eq:new_eta_choice}
        \eta(\bx) = \beta_{\rm max}(\bx) \| \bC \|_2,
        \quad \beta_{\rm max}(\bx)  = \max_{1 \leq i \leq K} \beta_i(\bx),
        %\nonumber
    \end{equation}
    to satisfy \eqref{eq:R_pg}--\eqref{eq:R_pg_2}, and thereby \eqref{eq:R_relate}.
\end{enumerate}

We apply Proposition~\ref{prop:gen_mm_conv} to the penalty-added sum-MLOPS function in \eqref{eq:sum_mlops_for_thm}.
Proposition~\ref{prop:gen_mm_conv} readily extends to the complex-domain case. 
The majorant \eqref{eq:maj_for_thm} naturally satisfies assumption (a) of Proposition~\ref{prop:gen_mm_conv}.
Let us evaluate assumption (b).
%An evaluation is as follows. 
The error $h_{\bar{\bx}}$ equals 
$h_{\bar{\bx}}(\bx) = \psi(\bx|\bar{\bx}) - \phi(\bx)$,
and 
\begin{align}
    \nabla h_{\bar{\bx}}(\bx)  &  = \nabla_\bx \psi(\bx|\bar{\bx}) - \nabla \phi(\bx) \nonumber \\
    & = \nabla \phi(\bar\bx) + 2 \bS(\bar{\bx}) (\bx -\bar{\bx}) - \nabla \phi(\bx).
    \nonumber
\end{align}
It follows that, for any $\bx, \by \in \Cbb^n$,
\begin{align*}
    % & 
    \| \nabla h_{\bar{\bx}}(\by)  - \nabla h_{\bar{\bx}}(\bx) \|_2 
   % \\
    %& \qquad 
    & 
    = \|  2 \bS(\bar{\bx}) (\by - \bx) - \nabla \phi(\by) + \nabla \phi(\bx) \|_2 \\
    & 
    %\qquad 
    \leq 2 \| \bS(\bar{\bx}) \|_2 \| \by - \bx \|_2 + \| \nabla \phi(\by) - \nabla \phi(\bx) \|_2 \\
    & 
    %\qquad 
    \leq 2 \| \bC \|_2 \| \by - \bx \|_2 + 2 \| \bC \|_2 \| \by - \bx \|_2 \\
    & 
    %\qquad 
    = 4 \| \bC \|_2 \| \by - \bx \|_2,
\end{align*}
where the last inequality is due to \eqref{eq:R_relate} and the Lipschitz continuous gradient property of $\phi$ in Corollary~\ref{cor:lip_sum_mlops}.(b).
This means that $h_{\bar{\bx}}(\bx)$ has $4 \| \bC \|_2$-Lipschitz continuous gradient;
assumption (b) is verified.
Let us conclude.
 \begin{Theorem}
     \label{thm:pt1_main}
     {\bf (Convergence rate of the WMMSE-based scheme)}
     Consider the sum-MLOPS problem 
    \begin{equation} \label{eq:thm_pt_1main:prob}
        \min_{\bx} \, f(\bx) \quad \text{s.t. ~ $\bx \in \setX$}, 
    \end{equation}
where $f: \Cbb^n \rightarrow \Rbb$ is the penalty-added sum-MLOPS function in \eqref{eq:sum_mlops_for_thm};
$\setX \subseteq \Cbb^n$ is non-empty convex.
Assume that problem~\eqref{eq:thm_pt_1main:prob} has an optimal solution, denoted by $\bx^\star$.
Consider the WMMSE-based scheme
\begin{equation} \label{eq:thm_pt_1main:mm}
    \bx^{k+1} \in \argmin_{\bx \in \setX} \, g(\bx|\bx^k), \quad k=0,1,2,\ldots,
\end{equation}
where $g$ is given by \eqref{eq:maj_for_thm} and $\psi$ belongs to the WMMSE-based majorant family (see \eqref{eq:psi_wmmse_family}--\eqref{eq:R_relate}).
Then,
\begin{enumerate}[1.]
    \item it holds that
    \begin{align}
    \min_{k=1,\ldots,T} s(\bx^{k}) \leq 
        \sqrt{\frac{8 \| \bC \|_2 (f(\bx^0) - f(\bx^\star))}{T}};
        \label{eq:thm_pt_1main:stat}
    \end{align}
%    where $s(\cdot)$ is the stationary measure in \eqref{eq:stat_s}.
    \item for the sum-rate problem case in \eqref{eq:sum_rate_prob}, 
    the term $\| \bC \|_2$ in  \eqref{eq:thm_pt_1main:stat}   has a further expression
    \begin{align}
    \| \bC \|_2 = \frac{\sigma_{\rm max}(\bH)^2}{\sigma_v^2},
        \label{eq:thm_pt_1main:stat2}
    \end{align}
    where $\bH = [~ \bh_1,\ldots,\bh_K ~]$;
    \item if $\rho(\bx) = 0$, then \eqref{eq:thm_pt_1main:stat} has a further upper bound
    \begin{align}
    \min_{k=1,\ldots,T} s(\bx^{k}) & \leq \sqrt{ \frac{16 \sqrt{K} \| \bC \|_2^{3/2}  \| \bx^0 - \bx^\star \|_2}{T}};
        \label{eq:thm_pt_1main:stat3}
    \end{align}
    \item if $\bx^{k+1}$ is an approximate solution to the problem in \eqref{eq:thm_pt_1main:mm},
    then, under assumptions (c) and (d) of Proposition~\ref{prop:gen_mm_conv}, 
    \begin{align}
    \label{eq:thm_pt_1main:stat4}
    \min_{k=1,\ldots,T} s(\bx^{k}) \leq 
        \sqrt{\frac{8 \| \bC \|_2 (f(\bx^0) - f(\bx^\star))}{T}} + \frac{\sum_{k=1}^T \varepsilon_k}{T}.
\end{align}

\end{enumerate}
\end{Theorem}

Statements 1 and 4 directly follow from the preceding proof.
Statement 3 is obtained by applying the Lipschitz continuous property of $\phi$ in Corollary~\ref{cor:lip_sum_mlops}.(a) to \eqref{eq:thm_pt_1main:stat}.
For Statement 2, we see from \eqref{eq:A_instance}--\eqref{eq:B_instance} that 
\begin{equation}
     \bC_i = \frac{1}{\sigma_v^2} [ \bI \otimes(\bh_i \bh_i^\her) ].
     \nonumber
 \end{equation}
 This leads to 
 \begin{equation}
     \bC = \frac{1}{\sigma_v^2} [ \bI \otimes(\bH  \bH^\her) ],
     %\quad \bH = [~ \bh_1, \ldots, \bh_K ~],
     \nonumber
 \end{equation}
 and consequently
 \begin{equation}
    \| \bC \|_2 = \frac{1}{\sigma_v^2} \sigma_{\rm max}(\bH)^2.
     \nonumber
 \end{equation}

\subsection{Implications of the Convergence Result}
\label{sect:discussion_convergence}

Let us discuss the implications of Theorem~\ref{thm:pt1_main}.

 \begin{enumerate}[1.]
    \item {\em Convergence rate:} As the main result, the bound in 
 \eqref{eq:thm_pt_1main:stat} indicates that the WMMSE-based scheme is guaranteed to find an $\epsilon$-stationary point in $\mathcal{O}(1/\epsilon^2)$ iterations.
 This convergence rate guarantee is in line with that of many non-convex first-order optimization results \cite{beck2017first}.

     \item {\em High-SNR slow convergence:}
     %Second, 
     Eqs.~\eqref{eq:thm_pt_1main:stat} and \eqref{eq:thm_pt_1main:stat2} suggest that for the sum-rate problem, the WMMSE-based scheme may converge slower for higher SNRs.
 To put this into context, consider the sum-power constraint case in \eqref{eq:sumpow_con}.
 Applying \eqref{eq:thm_pt_1main:stat2} and $\| \bx^0 - \bx^\star \|_2 \leq 2 \sqrt{P}$ to \eqref{eq:thm_pt_1main:stat3}, we obtain a simplified bound
\begin{equation}
    \min_{k=1,\ldots,T} s(\bx^{k})  \leq \sqrt{ \frac{32 \sqrt{K P} }{T} 
    %\frac{\sigma_{\rm max}(\bH)^3}{\sigma_v^3} 
    \frac{\| \bH \|_\fro^3}{\sigma_v^3}
    }. 
    \nonumber 
\end{equation}
The right-hand side of the above bound is seen to scale with the input SNR, 
hinting at the possibility of high-SNR slow convergence.

\item {\em Inexact WMMSE:} 
%Third, 
Eq.~\eqref{eq:thm_pt_1main:stat4} reveals that the WMMSE-based scheme has robustness to 
%a certain amount of 
errors in the solution $\bx^k$, 
as far as the term $(\sum_{k=1}^T \varepsilon_k)/T$, which reflects the average solution accuracy over iterations, is small when the method terminates.
This result is useful
%in situations where 
when
the MM step does not have a simple solution and requires a numerical solver---such as the per-antenna power constraint case and the sparse penalty case. The result relaxes the requirement of a highly accurate, but possibly computationally expensive, solution at each MM step, 
%which can be computationally inefficient to achieve, 
and permits us to employ less precise, but computationally lighter, MM updates.

\item {\em Relative   tightness of XMMSE, WMMSE and PG:} 
%Fourth, 
From the 
%above development 
derivations in the last subsection,
one can see that 
\begin{equation}
    \label{eq:wmmse_tightness}
    \psi_{\rm xmmse}(\by|\bx) \leq \psi_{\rm wmmse}(\by|\bx) \leq \psi_{\rm pg}(\by|\bx),
\end{equation}
for all $\bx,\by \in \Cbb^n$,
where $\psi_{\rm xmmse}$, $\psi_{\rm wmmse}$ and $\psi_{\rm pg}$ represent the XMMSE, WMMSE and PG majorants of $\phi$, resp.
It indicates that XMMSE gives the tightest upper-bound approximation, followed by WMMSE, and then PG---which suggests that XMMSE may converge faster than WMMSE, and WMMSE faster than PG.
However, we should also notice that each method has a different per-iteration complexity. We will benchmark the overall runtimes in the numerical experiment section.

\item {\em Non-convex penalty:}
If we examine the assumptions of Theorem~\ref{thm:pt1_main} closely, one will see that the penalty function $\rho$ needs not be convex.
In fact, if $\bx^{k+1}$ is only a stationary point of the MM problem  \eqref{eq:thm_pt_1main:mm}, then, under the reasonable assumption of %objective value descent  
$g(\bx^{k+1}|\bx^k) \leq g(\bx^{k}|\bx^k)$,
%(assumption (c) in Proposition~\ref{prop:gen_mm_conv}), 
the MM scheme still enjoys the same convergence result \eqref{eq:thm_pt_1main:stat} as the exact MM.
%This favorable property may be useful for future studies on non-convex penalties.
We have exploited this opportunity in \cite{yin2027exact}, where we consider a non-convex sparse penalty and numerical results show that WMMSE works in the non-convex penalty case.

\item {\em Application scope:}
    Our study considers the standard multiuser MISO downlink scenario but its scope is not limited by that.
    Our analysis framework is founded on a generalization of the standard multiuser MISO rate function, specifically, the MLOPS function.
    The framework is therefore general, having the capacity to cover a variety of scenarios. 
    As an illustrative example, consider a multi-cell extension of the multiuser MISO sum-rate problem \eqref{eq:sum_rate_prob} for which
    \[
        {\sf SINR}_i(\bw) = \frac{ | \sum_{k \in \setK_i} \bh_{k,i}^\her \bw_{k,i} |^2}{\sum_{j \neq i} \sum_{k \in \setK_j} | \bh_{k,i}^\her  \bw_{k,j}|^2 + \sigma_v^2}, 
    \]
    where $\setK_i \subseteq \{ 1,\ldots,M \}$ indicates which base stations are cooperating to serve the $i$-th user;
    $M$ is the number of base stations;
    $\bh_{k,i}$ and $\bw_{k,i}$ are the channel and beamforming vectors from the $k$-th base station to the $i$-th user, resp.;
    $\bw$ denotes the concatenation of all the $\bw_{k,i}$'s.
    The corresponding rate functions can be represented by the MLOPS functions in the last section, and consequently our framework applies.
    In part two, we will have another application relating to sum ergodic-rate maximization.
 \end{enumerate}

\subsection{One-SVD Relaxed-WMMSE}
\label{sect:1svd_r_wmmse}

While convergence rate analysis is our focus, we are also interested in algorithms under the above established WMMSE framework.
To put it into perspective, consider the WMMSE scheme in the sum-power constraint case:
\[
    \bx^{k+1} \in \argmin_{\| \by \|_2^2 \leq P} \, \langle \nabla \phi(\bx^k),\by \rangle + \| \bS(\bx^k)^{1/2} (\by - \bx^k) \|_2^2.
\]
%{\purple [change $\by$ back to $\bx$, as we used $\bx$ in the above.]}
%{\red [I disagree, actually. Starting from Section IV, we actually use a lot of $\by$ when describing $\psi(\by|\bx)$.]}
This problem can be solved by a line search algorithm, which requires the eigendecomposition (EVD) of $\bS(\bx^k)$ to conduct line search efficiently.
For the sum-rate problem \eqref{eq:sum_rate_prob}, the problem structure allows WMMSE to reduce the EVD task to computing one $N \times N$ SVD.
%; the computational requirement rises to $K$ SVDs for XMMSE; WSR-MM+ or PG does not require SVD computations due to the scaled identity structure of $\bS(\bx^k)$.
Now we consider the following 
\begin{equation}
        \label{eq:R_rwmmse}
        \bS(\bx)
 = \beta_{\rm max}(\bx) \bC.
    %\succeq \sum_{i=1}^K  \beta_i(\bx) \bC_i.
    \end{equation}
%As seen above, 
This is a relaxation of WMMSE (see \eqref{eq:R_wmmse}), and we will call it relaxed WMMSE (RWMMSE).
%{\purple [How about RWMMSE? In simulations, we use dash for extrapolation, line search, etc]}. {\red [Ken: I am okay with this. Experiment and see how it goes.]} 
This choice falls into the scope of the WMMSE-based scheme (as it satisfies \eqref{eq:R_relate}), and it enjoys the convergence guarantees in Theorem~\ref{thm:pt1_main}.
RWMMSE saves us from SVD computation at each iteration. 
The EVD of $\bS(\bx^k)$ is merely a scaled version of the EVD of $\bC$.
%We can pre-compute the EVD of $\bC$, and use it for all iterations in the line search.
For the sum-rate problem, we can pre-compute one $N \times N$ SVD and use it in the line search of all iterations.
The details are described in Appendix~\ref{supp_sec:line_search}.
% Section~\ref{supp_sec:line_search} of the supplemental material.
Numerical results in the next section will show that RWMMSE has competitive runtime performance.

%-------------------------------------------------
\section{Numerical Results}
\label{sec:simulation}

In this section we provide numerical results.

\subsection{Simulation Settings}

We consider the sum-rate problem \eqref{eq:sum_rate_prob} under the sum-power constraint case \eqref{eq:sumpow_con}.
The sum-power limit is set to $P=1$.
At each simulation trial, the channels $\bh_i$'s are generated as 
\begin{equation}
    %\label{eq:sim_channel_model}
    \bh_i=\alpha_i\tilde{\bh}_i,
    \nonumber 
\end{equation}
where $\alpha_i\sim{\cal CN}(0,1)$   and $\tilde{\bh}_i\sim{\cal CN}(\bzero,\bI)$, which model large-scale and small-scale fading, resp. 
The SNR is defined as $P/\sigma_v^2$.
We consider the WMMSE, XMMSE, RWMMSE, WSR-MM+ and PG algorithms.
The step-size rule of PG is chosen as \eqref{eq:new_eta_choice}.
The step-size rule of WSR-MM+ follows that of the original work;
see \cite{zhang2023discerning}, the ``practical selection'' described before (57).
We initialize all the algorithms by the same initialization, which is zero-forcing (ZF) beamforming.
The stopping rule of the algorithms is 
\begin{equation}
\label{eq:sim_stopping_rule}
    \left\|
    \Pi_{\setW}
    \bigl(\bw^k-\nabla f(\bw^k)\bigr)-\bw^k
    \right\|_2
    \leq 10^{-3},
    %\nonumber 
\end{equation}
where $\Pi_{\setW}(\bw) \in \argmin_{\bv \in \setW} \| \bw - \bv \|_2$ is the projection of $\bw$ onto $\setW$. We also stop the algorithm if the number of iterations is too large, specifically, $20,000$.
All the experiments were implemented in MATLAB R2024b and executed in CPU mode on  Linux desktop equipped with an Intel Core Ultra 7 265K processor and 128~GB of RAM.

\subsection{Convergence Speed}

\begin{figure*}[!t]
    \centering
    \begin{subfigure}[t]{0.32\linewidth}
      \centering
      \includegraphics[width=\textwidth]{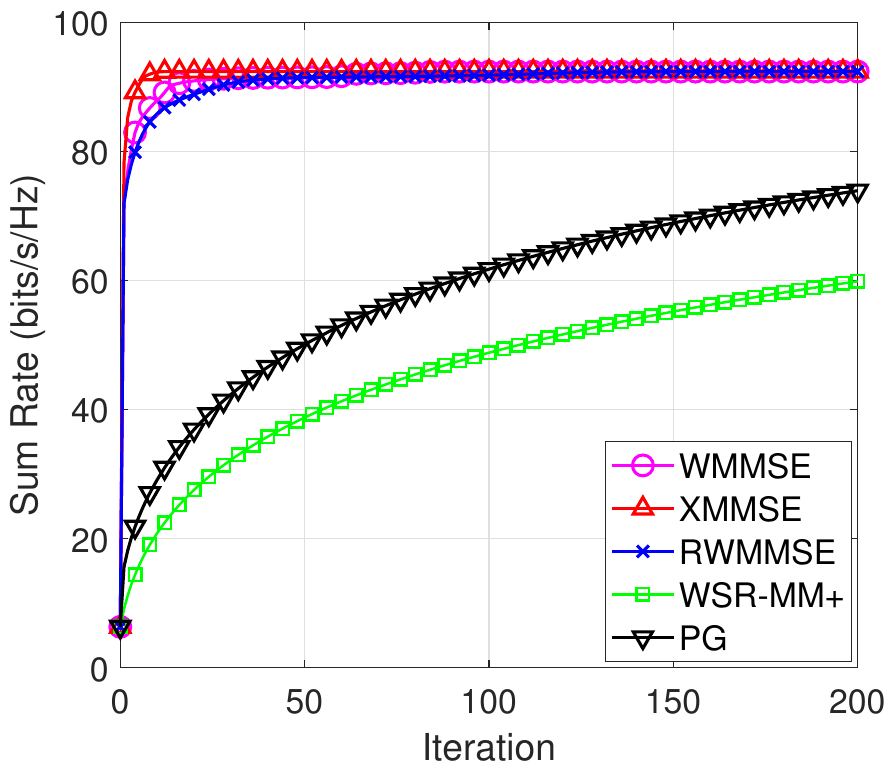}
      \caption{SNR = 10 dB}
    \end{subfigure}\hfill
    \begin{subfigure}[t]{0.32\linewidth}
      \centering
      \includegraphics[width=\textwidth]{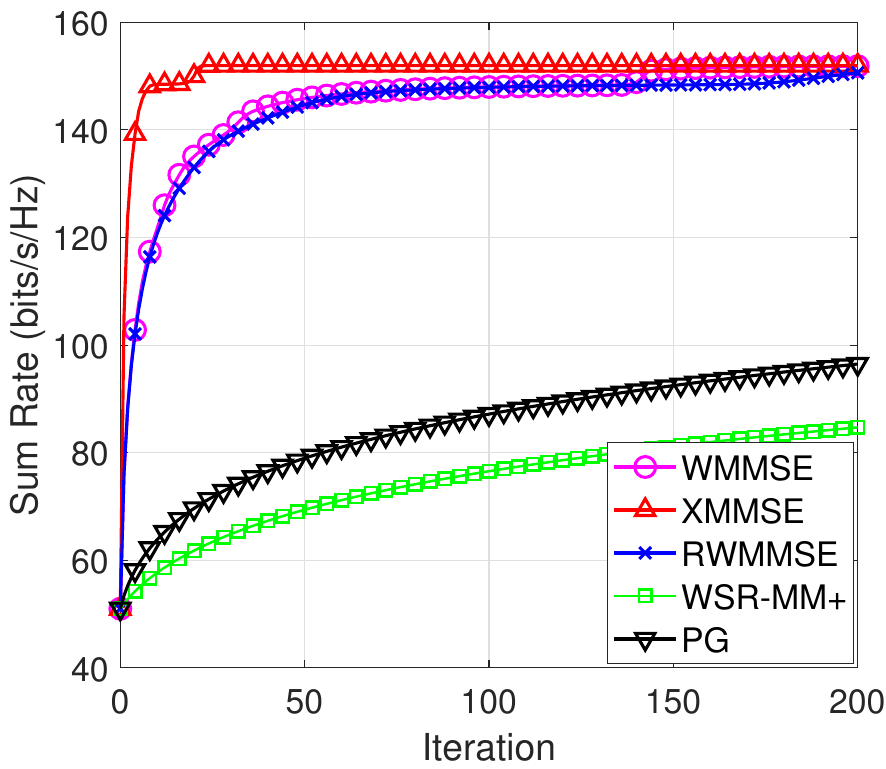}
      \caption{SNR = 20 dB} 
    \end{subfigure}\hfill
    \begin{subfigure}[t]{0.32\linewidth}
      \centering
      \includegraphics[width=\textwidth]{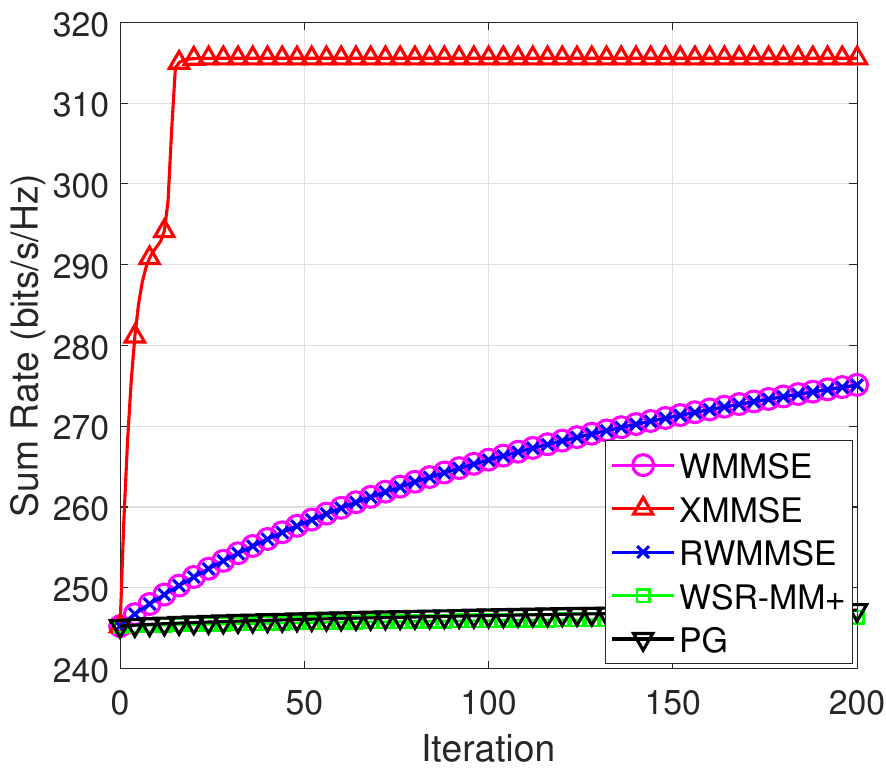}
      \caption{SNR = 40 dB} 
    \end{subfigure}

    \caption{Sum-rate convergence  for different SNRs, $K=N=32$.}\label{fig:conv32_TPC}
\end{figure*}

\begin{figure*}[!t]
    \centering
    \begin{subfigure}[t]{0.32\linewidth}
      \centering
      \includegraphics[width=\textwidth]{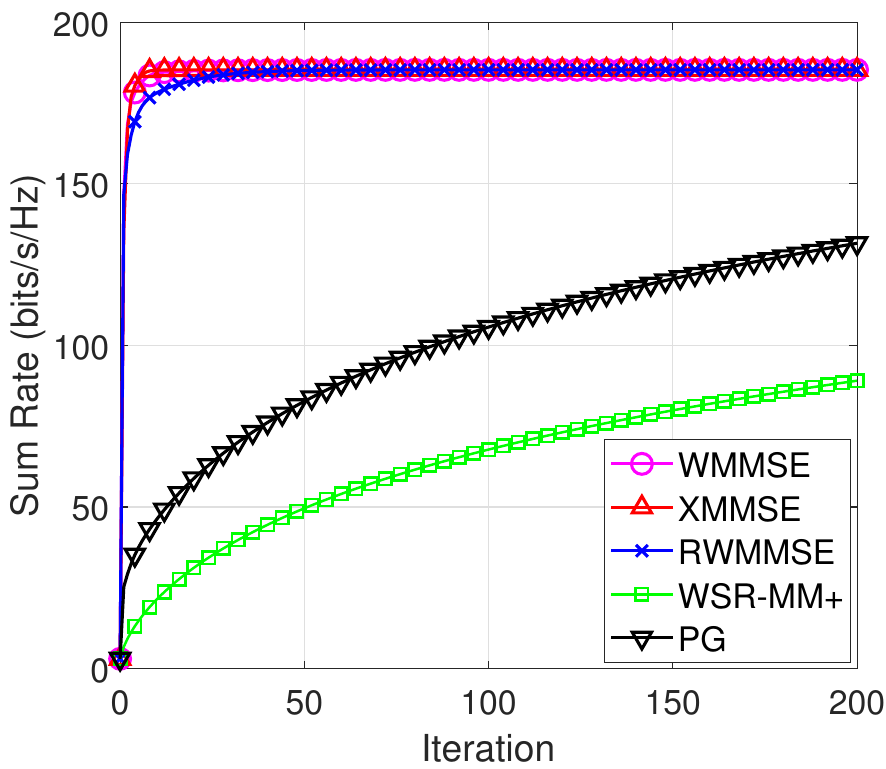}
      \caption{SNR = 10 dB}
    \end{subfigure}\hfill
    \begin{subfigure}[t]{0.32\linewidth}
      \centering
      \includegraphics[width=\textwidth]{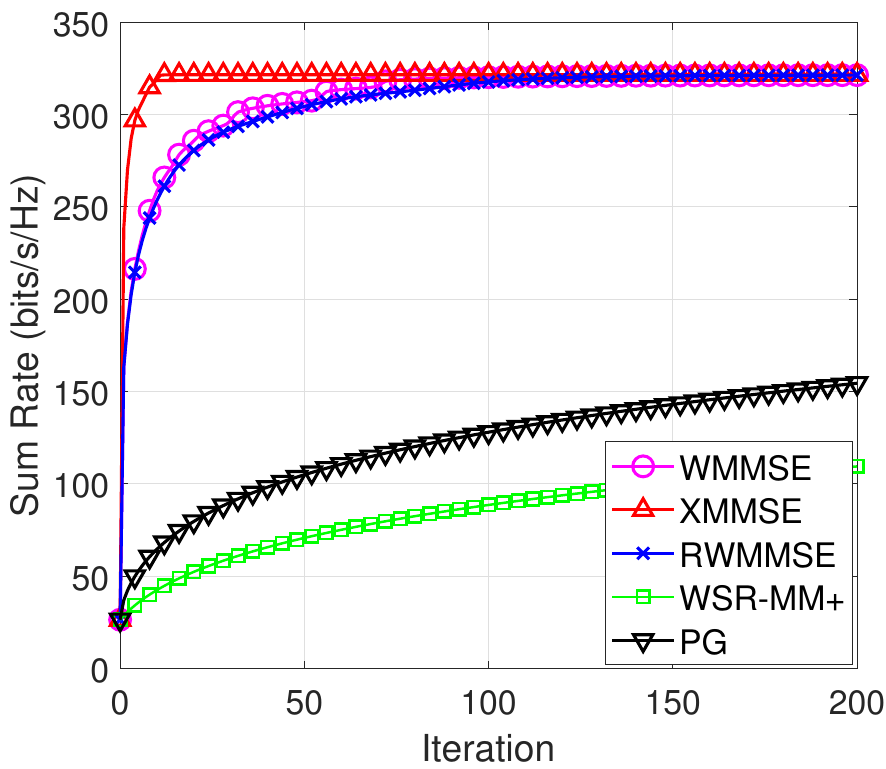}
      \caption{SNR = 20 dB} 
    \end{subfigure}\hfill
    \begin{subfigure}[t]{0.32\linewidth}
      \centering
      \includegraphics[width=\textwidth]{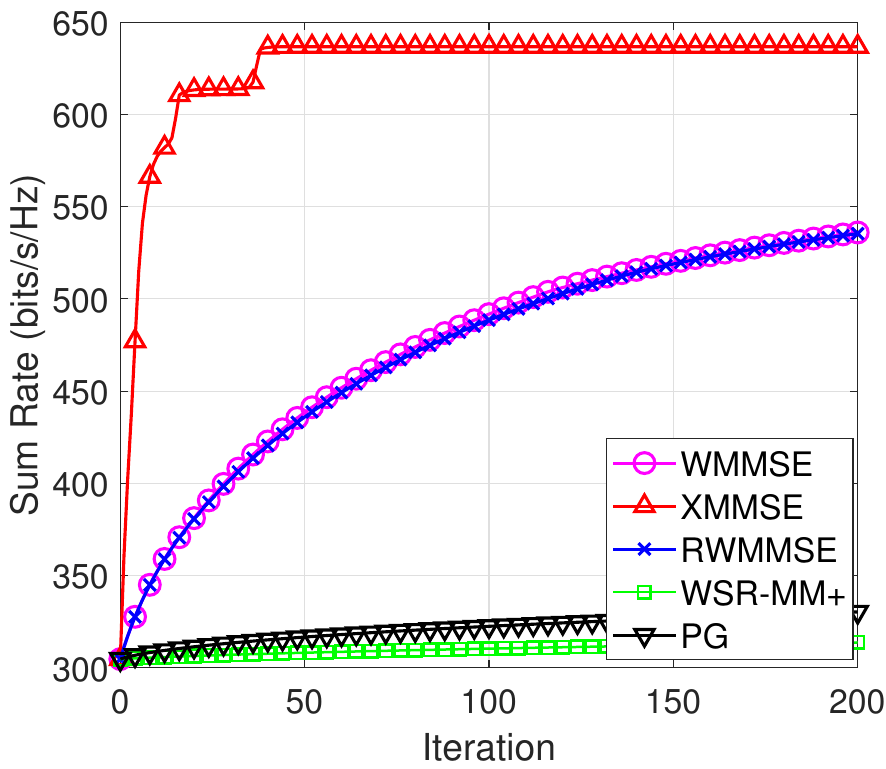}
      \caption{SNR = 40 dB} 
    \end{subfigure}

    \caption{Sum-rate convergence for different SNRs, $K=N=64$.}\label{fig:conv64_TPC}
\end{figure*}

Figs.~\ref{fig:conv32_TPC}-\ref{fig:conv64_TPC} give  one-realization illustrations of the sum rate of the various algorithms w.r.t. the iteration number $k$.
%; it is a one-realization illustration.
%an additional result with a larger problem size is provided in Appendix~\ref{sec:supple_simu}.
%Additional simulation results for a larger system size are provided in 
%Section~\ref{sec:supple_simu} of the supplemental material.
We see that WMMSE, RWMMSE, PG and WSR-MM+ converge slower as the SNR increases, which 
demonstrates the high-SNR slow convergence behaviors hinted at by  Theorem~\ref{thm:pt1_main}.
As for XMMSE, its iteration number to converge also rises with the SNR, though much less significant. 
Also, XMMSE has the fastest convergence, followed by WMMSE, then RWMMSE, then PG and WSR-MM+.
This observation is in agreement with the relative tightness result \eqref{eq:wmmse_tightness} of XMMSE, WMMSE and PG.

%----------------------------------

\begin{table}[h]
\centering
\caption{Average performance of the algorithms; $N=K=32$.}
\label{table:all_algorithms_K32}
%\scriptsize
\renewcommand{\arraystretch}{1.1}
	\resizebox{\linewidth}{!}{%
\begin{tabular}{l|M{10mm} M{12mm} M{12mm} |M{12mm} M{12mm} M{12mm}| M{12mm} M{12mm} M{12mm}|M{12mm} M{12mm} M{12mm}}
\toprule
\multirow{2}{*}{\textbf{Algorithm}}
& \multicolumn{3}{c|}{\textbf{SNR = 10 dB}}
& \multicolumn{3}{c|}{\textbf{SNR = 20 dB}}
& \multicolumn{3}{c|}{\textbf{SNR = 30 dB}}
& \multicolumn{3}{c}{\textbf{SNR = 40 dB}} \\
\cmidrule(lr){2-4}
\cmidrule(lr){5-7}
\cmidrule(lr){8-10}
\cmidrule(lr){11-13}
& SR & iter & time (s)
& SR & iter & time (s)
& SR & iter & time (s)
& SR & iter & time (s) \\
\midrule

WMMSE
& 58.83 & 180 & 0.047
& 104.91 & 893 & 0.279
& 157.39 & 4762 & 1.342
& 212.71 & 19091 & 5.502 \\

XMMSE
& 58.92 & {\bf 29} & 0.144
& 105.04 & {\bf 27} & 0.133
& {\bf 157.52} & {\bf 34} & \textbf{0.167}
& 212.74 & {\bf 42} & \textbf{0.208} \\

RWMMSE
& 58.85 & 223 & \textbf{0.011}
& 104.91 & 933 & \textbf{0.043}
& 157.45 & 4849 & 0.232
& {\bf 212.76} & 19112 & 1.162 \\

PG
& 58.94 & 3952 & 0.119
& {\bf 105.86} & 16490 & 0.495
&  156.87 & 20000 & 0.621
& 187.92& 20000 & 0.621 \\

WSR-MM+
& {\bf 58.96} & 15591 & 1.185
& 105.25 & 20000 & 1.519
& 137.63 & 20000 & 1.520
& 159.64 & 20000 & 1.522 \\

\bottomrule
\end{tabular}
}
\end{table}

\begin{table}[h]
\centering
\caption{Average performance of the algorithms; $N=K=64$.}
\label{table:all_algorithms_K64}
\renewcommand{\arraystretch}{1.1}
	\resizebox{\linewidth}{!}{%
\begin{tabular}{l|M{10mm} M{12mm} M{12mm} |M{12mm} M{12mm} M{12mm}| M{12mm} M{12mm} M{12mm}|M{12mm} M{12mm} M{12mm}}
\toprule
\multirow{2}{*}{\textbf{Algorithm}}
& \multicolumn{3}{c|}{\textbf{SNR = 10 dB}}
& \multicolumn{3}{c|}{\textbf{SNR = 20 dB}}
& \multicolumn{3}{c|}{\textbf{SNR = 30 dB}}
& \multicolumn{3}{c}{\textbf{SNR = 40 dB}} \\
\cmidrule(lr){2-4}
\cmidrule(lr){5-7}
\cmidrule(lr){8-10}
\cmidrule(lr){11-13}
& SR & iter & time (s)
& SR & iter & time (s)
& SR & iter & time (s)
& SR & iter & time (s) \\
\midrule

WMMSE
& 116.11 & 193 & 0.293
& 206.59 & 938 & 1.702
& 310.10 & 4896 & 7.724
& 418.70 & 19464 & 30.964 \\

XMMSE
& {\bf 116.19} & {\bf 31} & 2.021
& 207.01 & {\bf 33} & 2.036
& {\bf 310.78} & {\bf 40} & 2.617
& 418.71 & {\bf 45} & \textbf{2.912} \\

RWMMSE
& 116.15 & 243 & \textbf{0.064}
& 206.64 & 978 & \textbf{0.249}
& 310.42 & 4960 & \textbf{1.240}
& {\bf 418.78} & 19467 & 5.199 \\

PG
& 116.17 & 4980 & 0.774
& {\bf 207.67}  & 19388 & 2.877
& 309.41 & 20000 & 3.198
& 359.96 & 20000 & 3.198 \\

WSR-MM+
& 116.17 & 19995 & 8.181
& 200.41 & 20000 & 8.192
& 240.13 & 20000 & 8.185
& 279.15 & 20000 & 8.184 \\

\bottomrule
\end{tabular}
}
\end{table}
%-----------------------------------

\subsection{Average Performance}

Tables~\ref{table:all_algorithms_K32}--\ref{table:all_algorithms_K64}  show the sum rate, the number of iterations to converge, and the runtime of the various algorithms.
%an additional result with a larger problem size is provided in Appendix~\ref{sec:supple_simu}.
%Section~\ref{sec:supple_simu} of the supplemental material.
The results are averages over $100$ independent trials.
The abbreviations ``SR,'' ``iter,'' and ``time (s)'' in the tables stand for sum rate, number of iterations, and runtime (in seconds), resp.
The sum-rate performance of XMMSE, WMMSE and RWMMSE are seen to be nearly identical.
The sum-rate performance of 
PG and WSR-MM+ is weaker than the others for SNR $\geq 30$dB;
the reason, as we found out, is that there are instances where PG and WSR-MM+ converge too slowly and do not meet the stopping rule \eqref{eq:sim_stopping_rule} within the $20,000$ iteration limit.
The iteration performance of all the algorithms is consistent with that of the previous numerical result.
In addition, we see that the gap between WMMSE and RWMMSE is small.

Before describing the runtime performance, we illustrate in Table~\ref{table:total_runtime_vs_N_SNR20} the per-iteration computational cost of the various algorithms.
XMMSE is most expensive, followed by WMMSE, then RWMMSE, then PG or WSR-MM+.
We should recall that XMMSE requires $K$ SVDs at each iteration; WMMSE one SVD; and RWMMSE, PG and WSR-MM+ no SVD.
More precisely, RWMMSE requires one SVD, and that same SVD is used for all iterations.
The runtime performance shown in 
%Table~\ref{table:all_algorithms_K32}  
Tables~\ref{table:all_algorithms_K32}--\ref{table:all_algorithms_K64} 
indicates that for lower SNRs (e.g., SNR $\leq 20$dB), RWMMSE runs faster than the other algorithms;
and that for higher SNRs (e.g., SNR $\geq 40$dB), XMMSE has the fastest runtimes.
The advantage of XMMSE for higher SNRs is due to the fact that the other algorithms experience convergence slowdown for higher SNRs, and the fast convergence of XMMSE compensates its higher per-iteration cost.
On the other hand, RWMMSE has a low per-iteration cost and has a convergence speed comparable to that of WMMSE, which lead to better overall runtime performance.

\begin{table*}[!t]
\centering
\caption{Average per-iteration runtime ($\times 10^{-2}$ sec.) at
$\mathrm{SNR}=20$ dB.}\label{table:total_runtime_vs_N_SNR20}
	\renewcommand{\arraystretch}{1.1}
	\resizebox{0.8\linewidth}{!}{%
\begin{tabular}{M{20mm}|M{32mm}M{32mm}M{32mm}M{32mm}M{36mm}}
\toprule
$N=K$
& \textbf{WMMSE}
& \textbf{XMMSE}
& \textbf{RWMMSE}
& \textbf{PG} \\
\midrule
16 & 0.0077 & 0.0557 & 0.0014  & \textbf{0.0010} \\
32 & 0.0306 & 0.4924 & 0.0045 &\textbf{0.0032} \\
48 & 0.0880 & 2.3169 & 0.0123 & \textbf{0.0081} \\
64 & 0.1810 & 6.5144 & 0.0254 &  \textbf{0.0159} \\
\bottomrule
\end{tabular}
}
\end{table*}

\begin{figure}[H]
    \centering
    \begin{subfigure}[t]{0.32\linewidth}
      \centering
      \includegraphics[width=\textwidth]{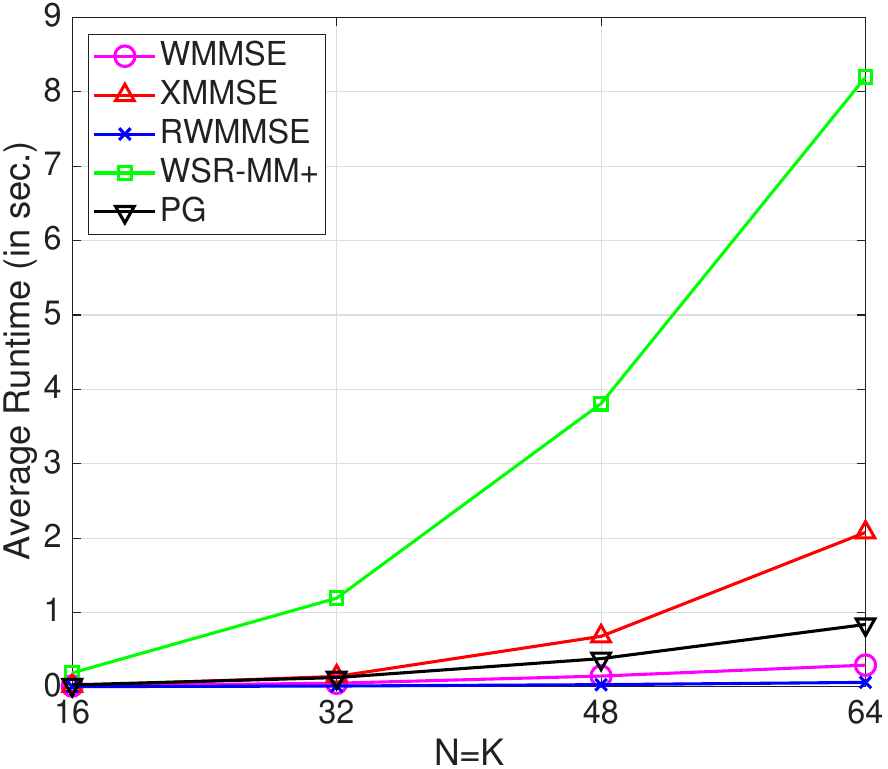}
      \caption{SNR = 10 dB}
    \end{subfigure}\hfill
    \begin{subfigure}[t]{0.32\linewidth}
      \centering
      \includegraphics[width=\textwidth]{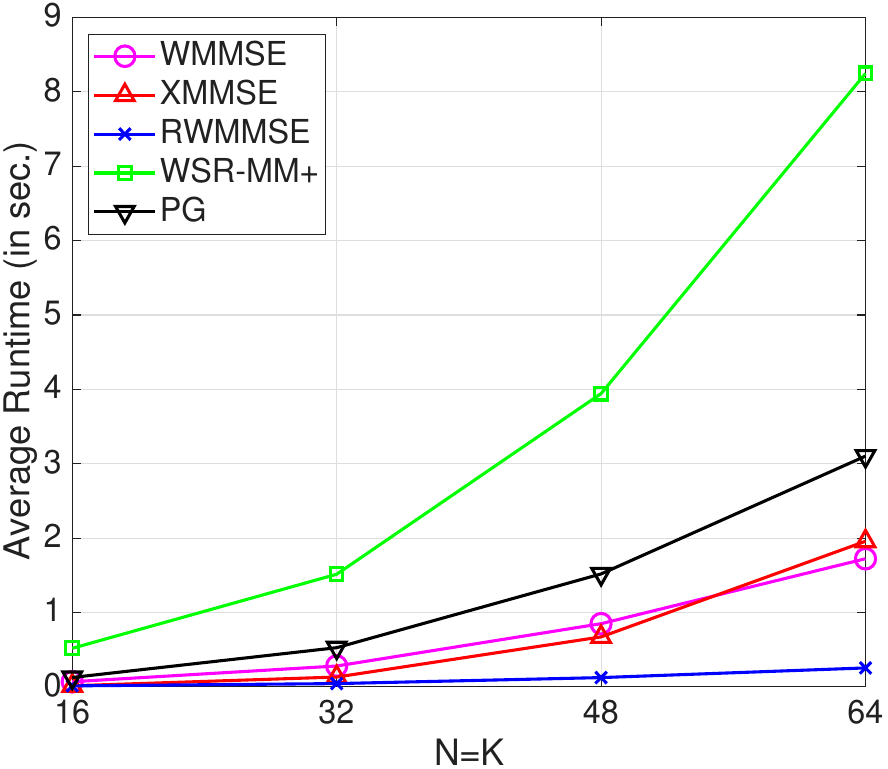}
      \caption{SNR = 20 dB} 
    \end{subfigure}\hfill
    \begin{subfigure}[t]{0.32\linewidth}
      \centering
      \includegraphics[width=\textwidth]{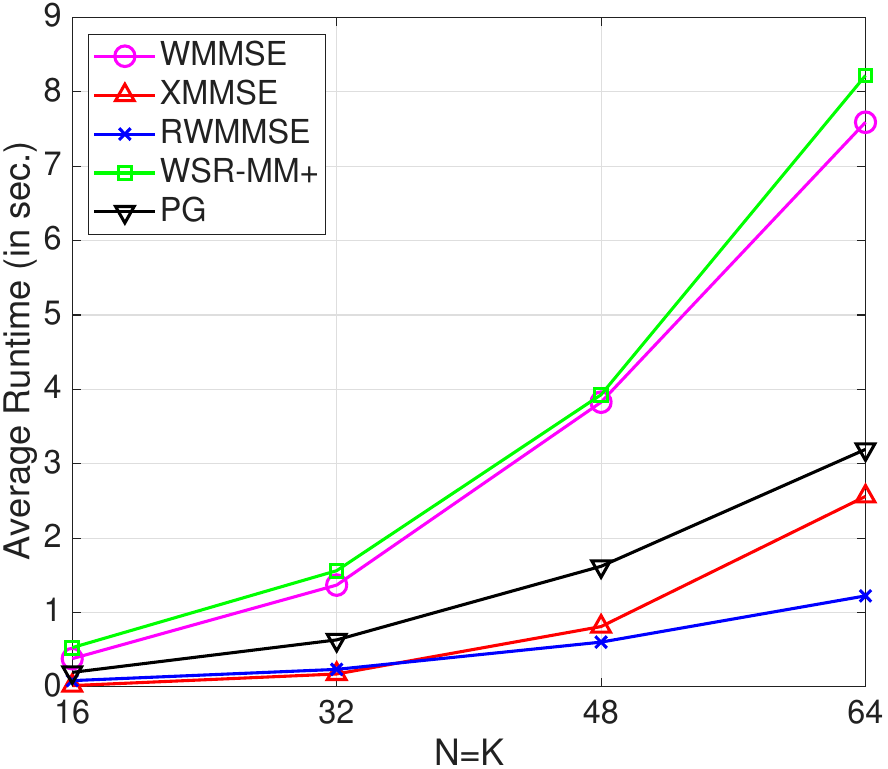}
      \caption{SNR = 30 dB} 
    \end{subfigure}

		\caption{Average  runtime versus the  system size with $N=K$.}
		\label{fig:total_runtime_vs_N}
\end{figure}

Fig.~\ref{fig:total_runtime_vs_N} further illustrates the runtime performance w.r.t. the problem size. 
We observe similar phenomena:
the runtimes of all the algorithms increase as the SNR increases, and the rise is much slower for XMMSE;
XMMSE is competitive for higher SNRs;
RWMMSE is promising for larger problem sizes.

%----------------------------
\section{Conclusion and Discussion}
\label{sec:conc}

As part one of this paper, we built a framework for analyzing the convergence rate of a family of WMMSE and gradient-based methods for multiuser MISO sum-rate maximization.
The summary of the results is relegated to the conclusion section of part two, to be described together with the results in part two.
In part two, we will further study three problems, namely, ergodic-rate maximization, extrapolation for acceleration, and rate-utility maximization.

\section*{Acknowledgment}

The authors would like to acknowledge Dr. Zheyu Wu at Imperial College London for a discussion on the Lipschitz continuity of the rate function in fall 2024, which provided one of the early inspirations for the authors to work on the problem in this paper.

\newpage

\appendix

\section*{Appendix}

\section{Signal Model for Multiuser MISO Downlink Channels}
\label{supp_sec:model}

Consider a standard single-cell multiuser MISO downlink scenario. A base station unit (BSU) transmits information signals to multiple users. The BSU has multiple transmit antennas, while every user has a single receive antenna. The channel is frequency-flat and static within a transmission time block. The received complex baseband discrete-time signals at the user terminals are modeled as 
\begin{equation}
    \label{eq:sig_mod}
    y_i[n] = \bh_i^\her \bx[n] + v_i[n],
    \quad n=0,1,\ldots,N_B-1,
\end{equation}
for $i=1,\ldots,K,$
where
$y_i[n] \in \Cbb$ is the received signal of the $i$-th user at discrete-time instant $n$;
$K$ is the number of users;
$\bh_i \in \Cbb^N$ represents the channel from the BSU to the $i$-th user;
$N$ is the number of transmit antennas at the BSU;
$\bx[n] \in \Cbb^N$ is the signal transmitted from the BSU, with $x_j[n]$ being the signal transmitted from the $j$-th antenna;
$v_i[n]$ is noise, and it is assumed that $v_i[n]$ is complex circular Gaussian distributed and is independent of any other random variable;
$N_B$ is the length of the transmission block.
The BSU employs the transmit beamforming scheme
\[
    \bx[n] = \sum_{i=1}^K \bw_i s_i[n]
\]
to send information signals to the users,
where $\{ s_i[n] \}_{n=0}^{N_B-1}$ is the information signal sequence for the $i$-th user;
$\bw_i \in \Cbb^N$ is the corresponding beamforming vector.
It is assumed that $\{ s_i[n] \}_{n=0}^{N_B-1}$ has zero mean $\Exp[ s_i[n] ] = 0$ and unit variance $\Exp[ |s_i[n]|^2 ]=1$, and $\{ s_i[n] \}_{n=0}^{N_B-1}$ is independent of $\{ s_j[n] \}_{n=0}^{N_B-1}$ for any $j \neq i$.
Under the above problem setting, the achievable rate of the $i$-th user is
\begin{equation}
    {\sf R}_i = \log(1 + {\sf SINR}_i ),
    \nonumber 
\end{equation}
where 
\begin{align}  
    {\sf SINR}_i
    & = \frac{ \Exp[ | \bh_i^\her \bw_i s_i[n] |^2 ] }{ \Exp[| \sum_{j \neq i}\bh_i^\her \bw_j s_j[n] + v_i[n] |^2]} \
    \nonumber \\
    & = \frac{| \bh_i^\her \bw_i |^2}{\sum_{j \neq i} | \bh_i^\her \bw_j |^2 + \sigma_v^2}
    \label{eq:SINR_sm}
\end{align}
is the SINR of the $i$-th user.
This achievable rate is information theoretic.
In practice, it is approached by applying a suitable modulation and coding scheme (MCS) in which a raw bit sequence is mapped to a coded symbol sequence $\{ s_i[n] \}_{n=0}^{N_B-1}$ with a rate that best matches the achievable rate;
see, e.g., \cite{mehlfuhrer2009}.

%---------------------------
\section{MMSE-SINR Identity}
\label{supp_sec:mmse_sinr_id}

Following the model in the last section, consider that the $i$-th user employs a linear receiver 
\[
     \hat{s}_i [n] = u_i^* y_i[n]
\]
to estimate its wanted signal $s_i[n]$, where $u_i \in \Cbb$ is the linear receiver coefficient. We seek MMSE estimation
\[
    u_i^{\rm mmse} = \argmin_{u_i \in \Cbb} \underbrace{\Exp[| s_i[n] - u_i^* y_i[n]|^2]}_{= {\sf MSE}_i(u_i)}.
\]
The MSE equals
\ifconfver
\begin{align*}
    & {\sf MSE}_i(u_i) \\
    & \quad = \Exp[|s_i[n]|^2] - 2 \Re( u_i^* \Exp[ s_i^*[n] y_i[n]]) + |u_i|^2 \Exp[ |y_i[n]|^2 ] \\
    & \quad = 1 - 2 \langle u_i, \bh_i^\her \bw_i \rangle + |u_i|^2 \left( \sum_{j=1}^K | \bw_j^\her \bh_i |^2 + \sigma_v^2 \right); 
\end{align*}
\else
\begin{align*}
   {\sf MSE}_i(u_i) &  = \Exp[|s_i[n]|^2] - 2 \Re( u_i^* \Exp[ s_i^*[n] y_i[n]]) + |u_i|^2 \Exp[ |y_i[n]|^2 ] \\
    &   = 1 - 2 \langle u_i, \bh_i^\her \bw_i \rangle + |u_i|^2 \left( \sum_{j=1}^K | \bw_j^\her \bh_i |^2 + \sigma_v^2 \right); 
\end{align*}
\fi
one can readily show that
\[
    u_i^{\rm mmse} = \frac{1}{ \sum_{j=1}^K | \bw_j^\her \bh_i |^2 + \sigma_v^2} \bh_i^\her \bw_i;
\]
and the corresponding MMSE is 
\begin{align*}
    {\sf MMSE}_i & := \min_{u_i \in \Cbb} {\sf MSE}_i(u_i) 
         = 1 - \frac{ |\bh_i^\her \bw_i|^2}{\sum_{j=1}^K | \bw_j^\her \bh_i |^2 + \sigma_v^2}.
\end{align*}
The MMSE can further be expressed as
\begin{align*}
    {\sf MMSE}_i & 
         =  \frac{ \sum_{j=1}^K | \bw_j^\her \bh_i |^2 + \sigma_v^2- |\bh_i^\her \bw_i|^2}{\sum_{j=1}^K | \bw_j^\her \bh_i |^2 + \sigma_v^2} \\
         & = \frac{ \sum_{j \neq i} | \bw_j^\her \bh_i |^2 + \sigma_v^2}{|\bh_i^\her \bw_i|^2 + \sum_{j \neq i} | \bw_j^\her \bh_i |^2 + \sigma_v^2} \\
         & = \frac{ 1}{\frac{|\bh_i^\her \bw_i|^2}{\sum_{j \neq i} | \bw_j^\her \bh_i |^2 + \sigma_v^2} + 1} \\
         & = \frac{1}{{\sf SINR}_i + 1}.
\end{align*}
The above equation is called the MMSE-SINR identity. 
%The result dates back to as early as the 1990's {\red [X]}.

%---------------------------
\section{Signal Model for Ergodic MISO Downlink Channels}
\label{s}

Consider a multi-block extension of the model in Appendix~\ref{supp_sec:model}.
% Section~\ref{supp_sec:model} of this supplemental material.
%the last last subsection {\purple [ Section~\ref{supp_sec:model} of this supplemental material].}
\[
    y_i[n,m] = \bh_i^\her[m] \bx[n,m] + v_i[n,m],
    \quad n=0,1,\ldots,N_B-1,
\]
for $m=0,1,\ldots,M-1$.
Here, $m$ indicates the $m$-th block;
the signal model at each block is identical to the single-block model \eqref{eq:sig_mod};
the channels vary from block to block, and 
$\bh_i[m]$ denotes the channel at the $m$-th block.
The BSU does not know the channels $\bh_i[m]$.
It is assumed that every $\bh_i[m]$ follows a common distribution $\setD_i$, and the BSU has knowledge of $\setD_i$.
The BSU employs the beamforming scheme
\[
 \bx[n,m] = \sum_{i=1}^K \bw_i s_i[n,m],
\]
where $\{ s_i[n,m] \}_{n=0}^{N_B-1}$ denotes the information signal sequence at the $m$-th block.
The above setting leads to the ergodic rate
\[
    \bar{\sf R}_i = \Exp_{\bh_i \sim \setD_i} [ \log(1+{\sf SINR}_i(\bh_i))],
\]
where ${\sf SINR}_i(\bh_i)$ follows the same derivation as \eqref{eq:SINR_sm};
 see \cite{caire2018ergodic} and the references therein.
%According to \cite{caire2018ergodic}, t
The ergodic rate may practically be approached by the following strategy: For each $n$, apply an MCS to generate a coded symbol sequence $\{ s[n,m] \}_{m=0}^{M-1}$ whose data rate best matches $\bar{\sf R}_i$.
Or, we apply an MCS within and across blocks.

%---------------------------
\section{Line Search Algorithm for WMMSE, RWMMSE and XMMSE in the Sum-Power Constraint Case}
\label{supp_sec:line_search}

We describe the line search algorithm for the WMMSE, RWMMSE and XMMSE methods in the sum-power constraint case.
In the aforementioned setting, we are required to solve 
\begin{equation}
    \bw^{k+1} \in \argmin_{\bw} \, 
    %\psi_{\rm wmmse}(\bw|\bw^k) 
    \psi(\bw|\bw^k) 
    \quad \text{s.t. ~ $\| \bw \|_2^2 \leq P$}
    \label{eq:prob_to_linesearch}
\end{equation}
at each iteration, where $\psi$ denotes the majorant of WMMSE, RWMMSE or XMMSE.
First, consider WMMSE.
From \eqref{eq:wmmse_mm_step}, the WMMSE majorant can be shown to equal 
\begin{equation}
    \label{eq:line_search_t1}
    \begin{aligned}
        & \psi_{\rm wmmse}(\bw|\bw^k)  =  
        {\rm const.}
        %\bar{a} 
        - 2 \sum_{i=1}^K \langle \bb_i^k, \bw_i \rangle + \sum_{i=1}^K \bw_i^\her \bm M^k \bw_i,
    \end{aligned}
    \nonumber
\end{equation}
where 
\ifconfver
\begin{align*}
    \bm M^k & = \sum_{i=1}^{K} \beta_i^k \bh_i \bh_i^{\her},
    \qquad 
    \bb_i^k = \bh_i u_i^k \theta_i^k, \\
    u_i^k & = \frac{1}{\sum_{j=1}^K | \bh_i^\her \bw_j^k |^2 + \sigma_v^2} \bh_i^\her \bw_i^k, \\
    \theta_i^k & = \frac{1}{{\sf MMSE}_i(\bw^k)} = \frac{1}{1 - |\bh_i^\her \bw_i^k|^2/(\sum_{j=1}^K | \bh_i^\her \bw_j^k |^2 + \sigma_v^2)} \\
    & = \frac{1}{1 - (u_i^k)^* ( \bh_i^\her   \bw_i^k )}, \\
    \beta_i^k & = \theta_i^k | u_i^k |^2 \\
    & = \frac{1}{\sum_{j \neq i} | \bh_i^\her {\bw}_j^k |^2 +   \sigma_v^2}   - \frac{1}{\sum_{ j = 1}^K | \bh_i^\her {\bw}_j^k |^2 +   \sigma_v^2}.
\end{align*}
\else
\begin{align*}
    \bm M^k & = \sum_{i=1}^{K} \beta_i^k \bh_i \bh_i^{\her},
    \qquad 
    \bb_i^k = \bh_i u_i^k \theta_i^k, \\
    u_i^k & = \frac{1}{\sum_{j=1}^K | \bh_i^\her \bw_j^k |^2 + \sigma_v^2} \bh_i^\her \bw_i^k, \\
    \theta_i^k & = \frac{1}{{\sf MMSE}_i(\bw^k)} = \frac{1}{1 - |\bh_i^\her \bw_i^k|^2/(\sum_{j=1}^K | \bh_i^\her \bw_j^k |^2 + \sigma_v^2)}  = \frac{1}{1 - (u_i^k)^* ( \bh_i^\her   \bw_i^k )}, \\
    \beta_i^k & = \theta_i^k | u_i^k |^2  = \frac{1}{\sum_{j \neq i} | \bh_i^\her {\bw}_j^k |^2 +   \sigma_v^2}   - \frac{1}{\sum_{ j = 1}^K | \bh_i^\her {\bw}_j^k |^2 +   \sigma_v^2}.
\end{align*}
\fi
By the Karush-Kuhn-Tucker condition, the optimal solution to \eqref{eq:prob_to_linesearch} is 
\begin{equation}
    \label{eq:kkt_1}
    \bw_i(\mu) = ( {\bm M}^k + \mu \bI )^\dag {\bb}_i^k,
    \quad i=1,\ldots,K,
\end{equation}
where $\mu \geq 0$ is such that $\| \bw(\mu) \|_2^2 \leq P$ and  $\mu ( \| \bw(\mu) \|^2 - P ) = 0$;
we denote $\bw(\mu)= (\bw_1(\mu),\ldots,\bw_K(\mu))$.
%The line search algorithm for $\mu$ is as follows.
If $\| \bw(0) \|_2^2 \leq P$, then $\bw(0)$ is the solution.
If not, we first apply the eigendecomposition (EVD) $\bm M^k = \bQ \bLam \bQ^\her$, which is computed by SVD.
By noting that, for $\mu > 0$,
\begin{equation}
    \label{eq:line_search_p_eq}
    \| \bw_i(\mu) \|_2^2 = \| ( \bLam + \mu \bI )^{-1} \underbrace{\bQ^\her \bb_i^k}_{={\bc}_i} \|_2^2 = \sum_{j=1}^N \frac{|{c}_{ij}|^2}{(\lambda_j + \mu)^2},
\end{equation}
we can perform a line search (such as bisection search) to find $\mu$ such that 
\begin{equation}
    \label{eq:line_search_eq}
    \| \bw(\mu) \|_2^2 = \sum_{i=1}^K \sum_{j=1}^N \frac{|{c}_{ij}|^2}{(\lambda_{j} + \mu)^2}  = P.
\end{equation}
The line search algorithm description is complete.
Note that one SVD computation is required.

Second, consider the RWMMSE method in Section~\ref{sect:1svd_r_wmmse}. It can be  verified that the RWMMSE majorant equals
\ifconfver
\begin{equation}
    \begin{aligned}
         & \psi_{\rm RWMMSE}(\bw|\bw^k)  =  
        {\rm const.}
        %\bar{a} 
        \\ 
        & \quad - 2 \sum_{i=1}^K \langle \tilde{\bb}_i^k, \bw_i \rangle + \beta_{\rm max}^k \sum_{i=1}^K \bw_i^\her (\bH \bH^\her) \bw_i,
    \end{aligned}
    \nonumber
\end{equation}
\else
\begin{equation}
    \begin{aligned}
         & \psi_{\rm RWMMSE}(\bw|\bw^k)  =  
        {\rm const.}  - 2 \sum_{i=1}^K \langle \tilde{\bb}_i^k, \bw_i \rangle + \beta_{\rm max}^k \sum_{i=1}^K \bw_i^\her (\bH \bH^\her) \bw_i,
    \end{aligned}
    \nonumber
\end{equation}
\fi
where  $\bH = [~ \bh_1,\ldots, \bh_K ~]$,
\begin{align}
    \tilde{\bb}_i^k & = {\bb}_i^k + ( \beta_{\rm max}^k \bH \bH^\her - \bm M^k) \bw_i^k,
    \nonumber \\
    \beta_{\rm max}^k & = \max_{i=1,\ldots,K} \beta_i^k. \nonumber
\end{align}
The line search algorithm is the same as the above.
%for solving \eqref{eq:prob_to_linesearch} is the same as the above.
It requires the EVD of $\bH \bH^\her$, which can be pre-computed.
As a result, there is no need for the algorithm to compute SVDs.

Finally, consider XMMSE.
Its majorant can be shown to equal
%It can be shown that the XMMSE majorant is given by
\begin{equation}
    \begin{aligned}
        & \psi_{\rm xmmse}(\bw|\bw^k)  =  
        {\rm const.}
        %\bar{a} 
        - 2 \sum_{i=1}^K \langle \check{\bb}_i^k, \bw_i \rangle + \sum_{i=1}^K \bw_i^\her \check{\bm M}_i^k \bw_i,
    \end{aligned}
    \nonumber
\end{equation}
where 
\ifconfver
\begin{align*}
    \check{\bm M}_i^k & = {\alpha}_{i}^k \bh_i \bh_i^{\her} + \sum_{j\neq i} {\beta}_j^k \bh_j \bh_j^{\her},
    \nonumber \\
    \check{\bb}_i^k & = \frac{\bh_i^{\her} {\bw}_i^k }{|\bh_i^{\her} {\bw}_i^k |^2 } \log\left( 1+\frac{| \bh_i^\her {\bw}_i^k |^2}{\sum_{j \neq i} | \bh_i^\her {\bw}_j^k |^2 +   \sigma_v^2} \right) \bh_i,
    \nonumber \\
    {\alpha}_{i}^k & = \frac{1}{|\bh_i^{\her} {\bw}_i^k|^2} \log\left( 1+\frac{| \bh_i^\her {\bw}_i^k |^2}{\sum_{j \neq i} | \bh_i^\her {\bw}_j^k |^2 +   \sigma_v^2} \right) \\
    & \quad - \frac{1}{\sum_{ j = 1}^K | \bh_i^\her {\bw}_j^k |^2 +   \sigma_v^2}.
\end{align*}
\else
\begin{align*}
    \check{\bm M}_i^k & = {\alpha}_{i}^k \bh_i \bh_i^{\her} + \sum_{j\neq i} {\beta}_j^k \bh_j \bh_j^{\her},
    \nonumber \\
    \check{\bb}_i^k & = \frac{\bh_i^{\her} {\bw}_i^k }{|\bh_i^{\her} {\bw}_i^k |^2 } \log\left( 1+\frac{| \bh_i^\her {\bw}_i^k |^2}{\sum_{j \neq i} | \bh_i^\her {\bw}_j^k |^2 +   \sigma_v^2} \right) \bh_i,
    \nonumber \\
    {\alpha}_{i}^k & = \frac{1}{|\bh_i^{\her} {\bw}_i^k|^2} \log\left( 1+\frac{| \bh_i^\her {\bw}_i^k |^2}{\sum_{j \neq i} | \bh_i^\her {\bw}_j^k |^2 +   \sigma_v^2} \right)   - \frac{1}{\sum_{ j = 1}^K | \bh_i^\her {\bw}_j^k |^2 +   \sigma_v^2}.
\end{align*}
\fi
The line search algorithm is the same with the following modifications.
Eq.~\eqref{eq:kkt_1} is changed to
\begin{equation}
    %\label{eq:kkt_xmmse}
    \bw_i(\mu) = ( \check{\bm M}^k_i + \mu \bI )^\dag \check{\bb}_i^k,
    \quad i=1,\ldots,K.
    \nonumber 
\end{equation}
Let $\check{\bm M}_i^k = \bQ_i \bLam_i \bQ^\her_i$ be the EVD of $\check{\bm M}_i^k$.
Eq.~\eqref{eq:line_search_p_eq} is modified as
\[
    \| \bw_i(\mu) \|_2^2 = \| ( \bLam_i + \mu \bI )^{-1} \underbrace{\bQ^\her_i \check{\bb}_i^k}_{={\bc}_i} \|_2^2 = \sum_{j=1}^N \frac{|{c}_{ij}|^2}{(\lambda_{ij} + \mu)^2},
\]
while the line search condition in \eqref{eq:line_search_eq} is changed to
\[
    \| \bw(\mu) \|_2^2 = \sum_{i=1}^K \sum_{j=1}^N \frac{|{c}_{ij}|^2}{(\lambda_{ij} + \mu)^2}  = P.
\]
For the XMMSE case, the line search algorithm requires the EVDs of $\check{\bm M}_i^k$ for all $i$, which take $K$ SVD computations.

%requires $K$ SVD computations (specifically, those of the $\check{\bm M}_i^k$'s).

\section{Proof of Lemma~\ref{lem:mlops_lip}}
\label{sec:proof:lem:mlops_lip}

By the fundamental theorem of calculus, we have 
\beq
	\label{eq:proof:1_eq1}
	\varphi(\by) - \varphi(\bx) = \int_0^1 \langle \nabla \varphi(\bx+t(\by-\bx)),\by - \bx \rangle {\rm d}t.
\eeq 
For convenience, let $\bz = \bx+t(\by-\bx))$, $\bd = \by - \bx$, and $c = \bz^\her \bC \bz$. 
Also, observe \eqref{eq:mlops_diff_lcqf} and \eqref{eq:mlops_lcqf_grad}.
We see that 
\[
	\begin{aligned}
		| \langle \nabla \varphi_C(\bz),\bd \rangle | & = \frac{2}{c+1} | \Re(\bd^\her \bC \bz) | \\
		& \leq \frac{2}{c+1} \| \bC^{1/2} \bd \|_2 \| \bC^{1/2} \bz \|_2 \\
		& = \frac{2 \sqrt{c}}{c+1} \| \bC^{1/2} \bd \|_2 \\
		& \leq \| \bC^{1/2} \bd \|_2,
	\end{aligned}
\]
where the first inequality is due to the Cauchy-Schwarz inequality; the second inequality is due to $\sqrt{c}/(c+1) \leq 1/2$ for all $c \geq 0$.
Similarly we have 
\[
	| \langle \nabla \varphi_B(\bz),\bd \rangle | \leq \| \bB^{1/2} \bd \|_2 \leq \| \bC^{1/2} \bd \|_2.
\]
It follows that 
\[
	| \nabla \varphi(\bz),\bd \rangle | \leq | \nabla \varphi_C(\bz),\bd \rangle | + | \nabla \varphi_B(\bz),\bd \rangle | \leq 2 \| \bC^{1/2} \bd \|_2.
\]
Applying this result to \eqref{eq:proof:1_eq1} gives
\beq
	\begin{aligned}
		| \varphi(\by) - \varphi(\bx) | & \leq \int_0^1 | \nabla \varphi(\bx+t(\by-\bx)),\by - \bx \rangle | {\rm d}t \\
		& \leq 2 \| \bC^{1/2} \bd \|_2.
	\end{aligned}
	\nonumber 	
\eeq

\section{Proof of Lemma~\ref{lem:mlops_hess}}
\label{sec:proof:lem:mlops_hess}

Following the proof in Section~\ref{sec:mlops:hess}, 
%particularly, \eqref{eq:mlops_hess_sketch1}, we have
one can verify that 
\begin{align*}
    \nabla^2 \varphi_B(\bx) & \succeq \frac{2}{1+b} \bB - \frac{4 b}{(1+b)^2} \bB, \\
    \nabla^2 \varphi_C(\bx) & \preceq \frac{2}{1+c} \bC,
\end{align*}
where $b= \| \bB^{1/2} \bx \|_2^2$, $c= \| \bC^{1/2} \bx \|_2^2$. 
Let
\[
    \zeta(b) = \frac{2 b}{(1+b)^2} - \frac{1}{1+b}.
\]
From $\nabla^2 \varphi(\bx) = \nabla^2 \varphi_B(\bx) - \nabla^2 \varphi_C(\bx)$
we have
\begin{align*}
    \nabla^2 \varphi(\bx) & \succeq -2 \zeta(b) \bB - \frac{2}{1+c} \bC \\
    & = - 2 \left( \zeta(b) + \frac{1}{1+c} \right) \bB - \frac{2}{1+c} \bA \\
    & \succeq - 2 \left( \zeta(b) + \frac{1}{1+c} \right) \bB - 2 \bA.
\end{align*}
It can be shown that $\zeta(b)$ is increasing on $[0,3)$; $\zeta(b)$ is decreasing on $(3,\infty)$; and $\sup_{b \geq 0} \zeta(b) = \zeta(3) =1/8$.
If $c \leq 3$, then, by $b \leq c \leq 3$,
\begin{align*}
    \zeta(b) + \frac{1}{1+c} & \leq \zeta(c) + \frac{1}{1+c} = \frac{2 c}{(1+c)^2} \leq \frac{1}{2},
\end{align*}
where the last inequality is due to $c/(c+1)^2 \leq 1/4$ for $c \geq 0$.
If $c \geq 3$, then 
\begin{align*}
    \zeta(b) + \frac{1}{1+c} & \leq \sup_{a \geq 0} \zeta(a) + \frac{1}{1+3} = \frac{1}{8} + \frac{1}{4} \leq \frac{1}{2}.
\end{align*}
It follows that
\[
    \nabla^2 \varphi(\bx) \succeq -\bB - 2 \bA \succeq -2 \bC.
\]

\section{Proof of Lemma~\ref{lem:mlops_lb}}
\label{sec:proof:lem:mlops_lb}

First we review some complex-to-real conversion basics.
Let $\bx \in \Cbb^n, \bA \in \Hbb^n$.
As a notation, denote
\[
\tilde{\bx} = \begin{bmatrix} \Re(\bx) \\ \Im(\bx) \end{bmatrix}, \quad 
\tilde{\bA} = \begin{bmatrix} \Re(\bA) & - \Im(\bA) \\ \Im(\bA) & \Re(\bA) \end{bmatrix}.
\]
It holds that $\langle \bx, \by \rangle = \langle \tilde{\bx}, \tilde{\by} \rangle$; recall $\langle \bx, \by \rangle = \Re(\bx^\her \by)$. Also, 
\[
	\bx^\her \bA \bx  = \tilde{\bx}^\top \tilde{\bA} \tilde{\bx};
\]
note $\tilde{\bA} \in \Sbb^{2n}$.
In addition, let $f: \Cbb^n \rightarrow \Rbb$, and denote $\tilde{f}: \Rbb^{2n} \rightarrow \Rbb$ to be equal to $\tilde{f}(\tilde{\bx}) = f( \tilde{\bx}_1 + \jj \tilde{\bx}_2)$, where $(\tilde{\bx}_1,\tilde{\bx}_2) = \tilde{\bx}$.
We have 
\[
	\langle \nabla f(\bx), \by \rangle = \langle \nabla f(\tilde{\bx}), \tilde{\by} \rangle;
\]
recall $\nabla f(\bx) = \nabla_{\Re(\bx)} f(\bx) + \jj \nabla_{\Im(\bx)} f(\bx)$.
%; $\langle \bx, \by \rangle = \Re(\bx^\her \by)$.

Second, consider the problem at hand. 
The complex-domain MLOPS function $\varphi$ can be equivalently written as 
\[
	\tilde{\varphi}(\tilde{\bx}) = - \log\left(1 + \frac{\tilde{\bx}^\top \tilde{\bA} \tilde{\bx}}{\tilde{\bx}^\top \tilde{\bB} \tilde{\bx} + 1} \right).
\]
Applying \eqref{eq:mlops_lb_real} to the above $\tilde{\varphi}$, we obtain
\beq
	\label{eq:proof:3_t1}
	\tilde{\varphi}(\tilde{\by}) \geq \tilde{\varphi}(\tilde{\bx}) + \langle \nabla \tilde{\varphi}(\tilde{\bx}), \tilde{\by} - \tilde{\bx} \rangle - \| \tilde{\bC}^{1/2} (\tilde{\by} - \tilde{\bx}) \|_2^2.
\eeq 
By the above complex-to-real results, we can rewrite \eqref{eq:proof:3_t1} as
\[
	\varphi(\by) \geq \varphi(\bx) + \langle \nabla \varphi(\bx), \by - \bx \rangle -  \| \bC^{1/2} (\by - \bx ) \|_2^2.
\]

\section{Proof of Lemma~\ref{lem:maj_grad}}
\label{sec:proof:lem:maj_grad}

The result $\nabla \varphi(\bar{\bx}) = \nabla \psi(\bar{\bx})$ was shown in \cite[Proposition~1]{razaviyayn2013unified}.
Here we give a short alternative proof for the reader's interest.
Let $h(\bx) = \psi(\bx) - \varphi(\bx)$.
We have $h(\bx) \geq 0$ for all $\bx \in \Cbb^n$ and $h(\bar{\bx})= 0$.
It follows that 
\[
    \min_{\bx \in \Cbb^n} h(\bx)
\]
has an optimal solution, and $\bar{\bx}$ is a solution.
By the optimality condition $\nabla h(\bx) = \bzero$, we obtain the desired result $\nabla \varphi(\bar{\bx}) - \nabla \psi(\bar{\bx}) = \bzero$.

Additionally, suppose that $\psi$ equals
\begin{equation}
    \label{eq:proof:lem:maj_grad_t0}
    \psi(\bx) = p + \langle \bq, \bx \rangle + \tfrac{1}{2} \bx^\her \bR \bx 
\end{equation} 
for some $p \in \Rbb, \bq \in \Cbb^n, \bR \in \Hbb^n$.
We have
\begin{align}
    \nabla \varphi(\bar{\bx}) &  = \nabla \psi(\bar{\bx}) = \bq + \bR \bar{\bx}, 
    \label{eq:proof:lem:maj_grad_t1}
    \\
    \varphi(\bar{\bx}) &  = \psi(\bar{\bx}) = p + \langle \bq, \bar{\bx} \rangle + \tfrac{1}{2} \bar{\bx}^\her \bR \bar{\bx}. 
    \label{eq:proof:lem:maj_grad_t2}
\end{align}
Eq.~\eqref{eq:proof:lem:maj_grad_t1} can be rewritten as
\begin{equation}
    \label{eq:proof:lem:maj_grad_t3}
    \bq = \nabla \varphi(\bar{\bx}) - \bR \bar{\bx},
\end{equation}
and applying \eqref {eq:proof:lem:maj_grad_t3} to \eqref{eq:proof:lem:maj_grad_t2} gives
\begin{align}
    \label{eq:proof:lem:maj_grad_t4}
    p & = \varphi(\bar{\bx}) - \langle \nabla \varphi(\bar{\bx}), \bar{\bx} \rangle + \tfrac{1}{2} \bar{\bx}^\her \bR \bar{\bx}.
\end{align}
Putting \eqref{eq:proof:lem:maj_grad_t3} and \eqref{eq:proof:lem:maj_grad_t4} into \eqref{eq:proof:lem:maj_grad_t0} gives the desired result
\ifconfver
\begin{align}
    \psi(\bx) & = \varphi(\bar{\bx}) - \langle \nabla \varphi(\bar{\bx}), \bar{\bx} \rangle + \tfrac{1}{2} \bar{\bx}^\her \bR \bar{\bx} 
    \nonumber \\
    & \quad + \langle \nabla \varphi(\bar{\bx}), \bx \rangle - \langle \bR \bar{\bx}, \bx \rangle + \tfrac{1}{2} \bx^\her \bR \bx
    \nonumber \\
    & = \varphi(\bar{\bx})   +  \langle \nabla \varphi(\bar{\bx}), \bx - \bar{\bx} \rangle + \tfrac{1}{2} (\bx -\bar{\bx})^\her \bR (\bx -\bar{\bx}).
    \nonumber 
\end{align}
\else
\begin{align}
    \psi(\bx) & = \varphi(\bar{\bx}) - \langle \nabla \varphi(\bar{\bx}), \bar{\bx} \rangle + \tfrac{1}{2} \bar{\bx}^\her \bR \bar{\bx}   + \langle \nabla \varphi(\bar{\bx}), \bx \rangle - \langle \bR \bar{\bx}, \bx \rangle + \tfrac{1}{2} \bx^\her \bR \bx
    \nonumber \\
    & = \varphi(\bar{\bx})   +  \langle \nabla \varphi(\bar{\bx}), \bx - \bar{\bx} \rangle + \tfrac{1}{2} (\bx -\bar{\bx})^\her \bR (\bx -\bar{\bx}).
    \nonumber 
\end{align}
\fi

\section{Proof of Lemma~\ref{lem:mlops_maj_x}}
\label{sec:proof:lem:mlops_maj_x}

It is seen from \eqref{eq:mlops_q_x} and \eqref{eq:xmmse_psi} that $\psi(\by|\bx)$ is quadratic w.r.t. $\by$.
In particular, the quadratic term of $\psi(\by|\bx)$ is given by
\begin{align*}
	%& 
    \int_0^1 ( t \by^\her \bA \by + \by^\her \bB \by )\| \bu^\star_t(\bx) \|_2^2 {\rm d}t 
    %\\
	&
    =
    % & 
    \underbrace{\left( \int_0^1 t \| \bu^\star_t(\bx) \|_2^2 {\rm d}t \right)}_{= C_1} \by^\her \bA \by + \underbrace{\left(  \int_0^1 \| \bu^\star_t(\bx) \|_2^2 {\rm d}t \right)}_{=C_2}  \by^\her \bB \by,
\end{align*}
where $\bu^\star_t(\bx) = \bF^\her \bx/(1+ t \bx^\her \bA \bx + \bx^\her \bB \bx)$.
Let $a= \bx^\her \bA \bx$ and $b = \bx^\her \bB \bx$. The terms $C_1$ and $C_2$ are evaluated as
\begin{align*}
C_2 & = \int_0^1 \frac{a}{(1+ ta + b)^2} {\rm d} t 
\\
&
= - \left. \frac{1}{1+ta+b} \right|_0^1 \\
& = - \frac{1}{1+a+b} + \frac{1}{1+b} 
\\
&
= \beta(\bx), \\
C_1 & = \int_0^1 \frac{t a}{(1+ ta + b)^2} {\rm d} t \\
& = \int_0^1 \frac{1}{1+ ta + b} {\rm d} t - \int_0^1 \frac{1+b}{(1+ ta + b)^2} {\rm d} t \\
& = \left. \frac{1}{a} \log(1+ta+b) \right|_0^1 +  \left. \frac{1+b}{a} \frac{1}{1+ta + b} \right|_0^1  \\
& = \frac{1}{a} \log\left( \frac{1+a+b}{1+b}  \right) - \frac{1}{1+a+b} 
\\
&
: = \alpha(\bx).
\end{align*}
Also, 
\[
	\alpha(\bx) = \int_0^1 t \| \bu^\star_t(\bx) \|_2^2 {\rm d}t \leq \int_0^1  \| \bu^\star_t(\bx) \|_2^2 {\rm d}t = \beta(\bx).
\]
By applying Lemma~\ref{lem:maj_grad} to $\psi(\by|\bx)$, we obtain the desired result.

\section{Proof of Lemma~\ref{lem:ext_lip_grad}}
\label{sec:proof:lem:ext_lip_grad}

The proof is an extension of \cite{4264948};  see also \cite[Corollary 5.1]{berger2020quality}.
%{\purple [found this reference \cite{berger2020quality}; please see Corollary 5.1.]}
Suppose that $$ | \varphi(\by) - \varphi(\bx) - \langle \nabla \varphi(\bx), \by - \bx \rangle | \leq \tfrac{1}{2} \| \bR^{1/2} (\by - \bx ) \|_2^2 $$
for all $\bx, \by \in \Cbb^n$.
Let $\bd \in \Cbb^n$ be arbitrary.
Let $\| \bx \|_{\bR} = \| \bR^{1/2} \bx \|_2$ for notational convenience.
Then
\begin{align*}
	 \varphi(\by+ \bd) - \varphi(\bx) - \langle \nabla \varphi(\bx), \by + \bd - \bx \rangle ) & \leq \tfrac{1}{2} \| \by + \bd - \bx \|_{\bR}^2, \\
	 \varphi(\bx - \bd) -  \varphi(\by) - \langle \nabla \varphi(\by), \bx - \bd - \by \rangle ) & \leq \tfrac{1}{2} \| \bx - \bd - \by \|_{\bR}^2, \\
	-  \varphi(\by + \bd) + \varphi(\by) + \langle \nabla \varphi(\by), \bd  \rangle ) & \leq \tfrac{1}{2} \| \bd \|_{\bR}^2,  \\
	-  \varphi(\bx - \bd) +  \varphi(\bx) - \langle \nabla \varphi(\bx), \bd  \rangle ) & \leq \tfrac{1}{2} \| \bd \|_{\bR}^2.
\end{align*}
Adding the above four equations together yields
\begin{equation}
	\label{eq:proof:7_eq1}
	\langle \nabla \varphi(\by) - \nabla \varphi(\bx), \by - \bx + 2 \bd \rangle \leq 
	\| \by - \bx + \bd \|_{\bR}^2 + \| \bd \|_{\bR}^2.
\end{equation}
Assume the non-trivial case $\bR \neq \bzero$. Set
\[
	\bd = \frac{1}{2} \frac{  \nabla \varphi(\by) - \nabla \varphi(\bx) }{ \| \bR \|_2 } - \frac{1}{2} (\by- \bx).
\]
Then
\begin{align*}
	\by - \bx + 2 \bd & = \frac{  \nabla \varphi(\by) - \nabla \varphi(\bx) }{ \| \bR \|_2 }, \\
	\by - \bx + \bd & = \frac{1}{2} \frac{  \nabla \varphi(\by) - \nabla \varphi(\bx) }{ \| \bR \|_2 } + \frac{1}{2} (\by- \bx),
\end{align*}
and \eqref{eq:proof:7_eq1} becomes 
\begin{align*}
	\frac{\| \nabla \varphi(\by) - \nabla \varphi(\bx) \|_2^2}{\| \bR \|_2} 
	& \leq  \frac{\| \nabla \varphi(\by) - \nabla \varphi(\bx) \|_\bR^2}{2 \| \bR \|_2^2} +  \frac{\| \by - \bx \|_\bR^2}{2} \\
	& \leq \frac{\| \nabla \varphi(\by) - \nabla \varphi(\bx) \|_2^2}{2 \| \bR \|_2} +  \frac{\| \by - \bx \|_\bR^2}{2},
\end{align*}
where we have used $\| \nabla \varphi(\by) - \nabla \varphi(\bx) \|_\bR^2 \leq \| \bR \|_2 \| \nabla \varphi(\by) - \nabla \varphi(\bx) \|_2^2$.
The above equation can be re-organized as 
\[
	\| \nabla \varphi(\by) - \nabla \varphi(\bx) \|_2^2 \leq \| \bR \|_2 \| \by - \bx \|_\bR^2.
\]
This leads to the desired result.

\section{Proof of Proposition~\ref{prop:gen_mm_conv}}
\label{sec:proof:prop:gen_mm_conv}

Recall $h_{\bar{\bx}}(\bx) = g(\bx|\bar{\bx}) - f(\bx)$.
For convenience, let $g_k(\bx) = g(\bx|\bx^k)$, $h_k(\bx) = h_{\bx^k}(\bx)$.
Recall the assumptions:
\begin{enumerate}[(i)]
    \item $f$ and $g_k$ are directionally differentiable;
    \item $h_k$ is differentiable and has $L_h$-Lipschitz continuous gradient;
    \item $g$ is a majorant of $f$;

    \item $g_k(\bx^{k+1}) \leq g_k(\bx^k) = f(\bx^k)$, and thus it holds that
    %rhe descent condition 
    $f(\bx^{k+1}) \leq g_k(\bx^{k+1}) \leq f(\bx^k)$;
    \item $\bx^{k+1}$ is an $\varepsilon_{k+1}$ stationary point of 
    %the MM problem 
    $\min_{\bx \in \setX} g_k(\bx)$, which means that
    %at the $k$-th iteration, which has 
    \begin{equation}
        \label{eq:proof:prop:gen_mm_conv_t1}
        - \frac{g_k'(\bx^{k+1};\bx-\bx^{k+1})}{\| \bx - \bx^{k+1} \|_2} \leq \varepsilon_{k+1}, 
    %    ~ \text{$\forall$ $\bx \in \setX \setminus \{ \bx^{k+1} \}$}
    \end{equation}
    for all $\bx \in \setX \setminus \{ \bx^{k+1} \}$.
\end{enumerate}
From (i)--(ii) we have 
\begin{equation}
    \label{eq:proof:prop:gen_mm_conv_t2}
     f'(\bx;\bd) = g'_k(\bx;\bd) - \langle \nabla h_k(\bx), \bd \rangle,
\end{equation}
Applying \eqref{eq:proof:prop:gen_mm_conv_t2} and \eqref{eq:proof:prop:gen_mm_conv_t1} to  $s(\cdot)$ in \eqref{eq:stat_s} gives
\begin{align}
    s(\bx^{k+1}) & \leq \varepsilon_{k+1} + \sup_{\bx \in \setX \setminus \{ \bx^{k+1} \} } \frac{ \langle \nabla h_k(\bx^{k+1}), \bx - \bx^{k+1} \rangle}{\| \bx - \bx^{k+1} \|_2}
    \nonumber
    \\
    \label{eq:proof:prop:gen_mm_conv_t3}
    & \leq \varepsilon_{k+1} + \| \nabla h_k(\bx^{k+1}) \|_2,
\end{align}
where we have used the Cauchy-Schwarz inequality.
Since $h_k$ has $L_h$-Lipschitz continuous gradient, 
%by the quadratic bound property (cf. Section~\ref{sect:prelim_lip_con}) 
as a basic result
it holds that
\begin{equation}
    h_k(\by) \leq h_k(\bx) + \langle \nabla h_k(\bx), \by - \bx \rangle + \frac{L_h}{2} \| \by - \bx \|_2^2,
        ~ \forall ~ \bx, \by \in \Rbb^n.
    \nonumber 
\end{equation}
%for any $\bx, \by \in \Rbb^n$.
Setting $\bx = \bx^{k+1}$ and $\by = \bx^{k+1} - L_h^{-1} \nabla h_k(\bx^{k+1})$ gives
\begin{equation}
    h_k(\by) \leq h_k(\bx^{k+1}) - \frac{1}{2L_h} \| \nabla h_k(\bx^{k+1}) \|_2^2.
    \nonumber 
\end{equation}
Since $h_k(\by) \geq 0$ due to (iii), we can further write
\begin{align}
    \| \nabla h_k(\bx^{k+1}) \|_2^2 & \leq 2 L_h \, h_k(\bx^{k+1}) 
    \nonumber
    \\
    & = 2 L_h ( g_k(\bx^{k+1}) - f(\bx^{k+1} ) )
    \nonumber
    \\
    & \leq 2 L_h ( f(\bx^{k}) - f(\bx^{k+1} )  ),
    \label{eq:proof:prop:gen_mm_conv_t4}
\end{align}
where we have used (iv).
Putting \eqref{eq:proof:prop:gen_mm_conv_t4} into \eqref{eq:proof:prop:gen_mm_conv_t3} gives rise to 
\begin{equation}
    s(\bx^{k+1}) \leq \varepsilon_{k+1} + \sqrt{2 L_h} \sqrt{ f(\bx^{k}) - f(\bx^{k+1} ) },
    \nonumber 
\end{equation}
and subsequently
\begin{align}
    % & 
    \min_{k=0,\dots,T-1} s(\bx^{k+1})
    &
     \leq \frac{1}{T} \sum_{k=0}^{T-1} s(\bx^{k+1}) 
     \nonumber  \\
    & 
    %\qquad 
    \leq  \frac{\sum_{k=0}^{T-1} \varepsilon_{k+1} }{T} +\frac{\sqrt{2 L_h}}{T} \sum_{k=0}^{T-1} \sqrt{ f(\bx^{k}) - f(\bx^{k+1} ) }
    \nonumber  \\
    & 
    %\qquad 
    \leq  \frac{\sum_{k=0}^{T-1} \varepsilon_{k+1} }{T} +\frac{\sqrt{2 L_h}}{\sqrt{T}} \sqrt{ \sum_{k=0}^{T-1}  f(\bx^{k}) - f(\bx^{k+1} ) }
    \nonumber  \\
    & 
    %\qquad 
    =\frac{\sum_{k=0}^{T-1} \varepsilon_{k+1} }{T} + \frac{\sqrt{2 L_h}}{\sqrt{T}} \sqrt{ f(\bx^0) - f(\bx^{T}) }
    \nonumber  \\
    & 
    %\qquad 
    \leq \frac{\sum_{k=0}^{T-1} \varepsilon_{k+1} }{T} + \frac{\sqrt{2 L_h}}{\sqrt{T}} \sqrt{ f(\bx^0) - f(\bx^\star) },
    \nonumber
\end{align}
where the third equation is due to $\| \bz \|_1 \leq \sqrt{T} \| \bz \|_2$ for $\bz \in \Rbb^T$.
The desired result is obtained, and the proof is complete.

%\section{Additional Simulation Results}
%\label{sec:supple_simu}
%
%We provide additional simulation results on the convergence behaviors and average sum-rate performance of the algorithms.
%The simulation settings are identical to those in Fig.~\ref{fig:conv32_TPC} and Table~\ref{table:all_algorithms_K32}, except that the system size is increased to $N=K=64$.
%The results exhibit trends consistent with those observed in  Fig.~\ref{fig:conv32_TPC} and Table~\ref{table:all_algorithms_K32}.

%\bibliographystyle{ieeetr}
\bibliography{refs}

%\clearpage
%\StartSupplement
%\ifdefined\SupplementOnly\expandafter\endinput\fi
%\input{supplemental.tex}

\end{document}

%% file: sym_marco.tex
\newcommand\bw{\ensuremath{{\bm w}}}

\newcommand\bq{\ensuremath{{\bm q}}}
\newcommand\bx{\ensuremath{{\bm x}}}
\newcommand\by{\ensuremath{{\bm y}}}

\newcommand\bh{\ensuremath{{\bm h}}}
\newcommand\bH{\ensuremath{{\bm H}}}

\newcommand\be{\ensuremath{{\bm e}}}
\newcommand\bz{\ensuremath{{\bm z}}}

\newcommand\bR{\ensuremath{{\bm R}}}
\newcommand\bT{\ensuremath{{\bm T}}}
\newcommand\bX{\ensuremath{{\bm X}}}

\newcommand\bC{\ensuremath{{\bm C}}}
\newcommand\bc{\ensuremath{{\bm c}}}
\newcommand\ba{\ensuremath{{\bm a}}}

\newcommand\bA{\ensuremath{{\bm A}}}

\newcommand\bb{\ensuremath{{\bm b}}}
\newcommand\bg{\ensuremath{{\bm g}}}
\newcommand\bB{\ensuremath{{\bm B}}}

\newcommand\bmu{\ensuremath{{\bm \mu}}}

\newcommand\bF{\ensuremath{{\bm F}}}

\newcommand\bd{\ensuremath{{\bm d}}}

\newcommand\bu{\ensuremath{{\bm u}}}
\newcommand\bv{\ensuremath{{\bm v}}}
\newcommand\bSig{\ensuremath{{\bm \Sigma}}}

\newcommand\bS{\ensuremath{{\bm S}}}

\newcommand{\Rbb}{\mathbb{R}}
\newcommand{\Cbb}{\mathbb{C}}
\newcommand{\Hbb}{\mathbb{H}}
\newcommand{\Sbb}{\mathbb{S}}

\newcommand{\setD}{\mathcal{D}}

\newcommand{\setX}{\mathcal{X}}

\newcommand{\setW}{\mathcal{W}}

\newcommand{\setK}{\mathcal{K}}

\newcommand{\Exp}{\mathbb{E}}
\newcommand{\jj}{\mathfrak{j}}

\newcommand\bQ{\ensuremath{{\bm Q}}}
\newcommand\bLam{\ensuremath{{\bm \Lambda}}}

\newcommand{\bzero}{{\bm 0}}

\newcommand{\bI}{{\bm I}}

\newcommand\indfn[1]{{{\mathbbm 1}_{#1}}}

\newcommand\fro{\ensuremath{{\rm F}}}

\newcommand\her{\ensuremath{{\sf H}}}